\PassOptionsToPackage{unicode}{hyperref}
\PassOptionsToPackage{hyphens}{url}
\PassOptionsToPackage{dvipsnames,svgnames,x11names}{xcolor}
\documentclass[
  11pt,
  letterpaper,
]{article}
\usepackage{amsmath,amssymb}
\usepackage{iftex}
\ifPDFTeX
  \usepackage[T1]{fontenc}
  \usepackage[utf8]{inputenc}
  \usepackage{textcomp} 
\else 
  \usepackage{unicode-math} 
  \defaultfontfeatures{Scale=MatchLowercase}
  \defaultfontfeatures[\rmfamily]{Ligatures=TeX,Scale=1}
\fi
\usepackage{lmodern}
\ifPDFTeX\else
\fi
\IfFileExists{upquote.sty}{\usepackage{upquote}}{}
\IfFileExists{microtype.sty}{
  \usepackage[]{microtype}
  \UseMicrotypeSet[protrusion]{basicmath} 
}{}
\makeatletter
\@ifundefined{KOMAClassName}{
  \IfFileExists{parskip.sty}{%
    \usepackage{parskip}
  }{
    \setlength{\parindent}{0pt}
    \setlength{\parskip}{6pt plus 2pt minus 1pt}}
}{
  \KOMAoptions{parskip=half}}
\makeatother
\usepackage{xcolor}
\usepackage[margin=0.85in]{geometry}
\usepackage{longtable,booktabs,array,needspace}
\usepackage{calc} 
\usepackage{etoolbox}
\makeatletter
\patchcmd\longtable{\par}{\if@noskipsec\mbox{}\fi\par}{}{}
\makeatother
\IfFileExists{footnotehyper.sty}{\usepackage{footnotehyper}}{\usepackage{footnote}}
\makesavenoteenv{longtable}
\usepackage{graphicx}
\makeatletter
\def\maxwidth{\ifdim\Gin@nat@width>\linewidth\linewidth\else\Gin@nat@width\fi}
\def\maxheight{\ifdim\Gin@nat@height>\textheight\textheight\else\Gin@nat@height\fi}
\makeatother
\setkeys{Gin}{width=\maxwidth,height=\maxheight,keepaspectratio}
\makeatletter
\def\fps@figure{htbp}
\makeatother
\ifLuaTeX
  \usepackage{selnolig}  
\fi
\usepackage[numbers,sort&compress]{natbib}
\usepackage{bookmark}
\IfFileExists{xurl.sty}{\usepackage{xurl}}{} 
\hypersetup{
  pdftitle={Risk-Adaptive Higher-Order Correction for Finite-Shot Zero-Noise Extrapolation},
  pdfauthor={Huilong Li},
  colorlinks=true,
  linkcolor={black},
  filecolor={Maroon},
  citecolor={Blue},
  urlcolor={blue},
  pdfcreator={LaTeX via pandoc}}

\title{Risk-Adaptive Higher-Order Correction for Finite-Shot Zero-Noise
Extrapolation}
\author{Huilong Li}
\date{Hefei Meteorological Quantum Technology Innovation Research
Center}

\begin{document}
\maketitle

\subsection{Abstract}\label{abstract}

Under finite-shot conditions, zero-noise extrapolation (ZNE) may introduce model bias from omitted higher-order terms or amplify statistical variance at higher extrapolation orders. To balance model bias against statistical variance, we propose a region-adaptive higher-order correction method that adjusts a common weight for newly introduced terms using measurement data to improve intercept estimation. The bounded correction (Bounded) restricts the curvature correction weight to the unit interval, whereas Free correction allows any nonnegative weight. We use curvature correction from linear to quadratic extrapolation as the principal example and extend the risk formulation to higher-order fits. Under a Gaussian model with an exactly quadratic response and known covariance, the intercept mean squared error decomposes into a baseline variance and a scaled standardized curvature risk. We minimize maximum regret relative to class-specific oracle risks over a design interval of the squared curvature signal-to-noise ratio $\Gamma$. For prespecified intervals, we derive sufficient conditions for strict risk dominance of Free over Bounded. Without independent range information, we construct the design interval by inverting an equal-tailed noncentral chi-squared test using current measurements.

Gaussian risk calculations and finite-shot Pauli simulations show that the mean standardized risk of region-adaptive correction is comparable to or lower than that of optimal fixed ridge regression (Ridge) over the weak-curvature fixed design intervals examined. In the Gaussian model, Free reduces this mean risk relative to Ridge by 72.38\% and 89.44\% over two stronger-curvature design intervals. Using 75\% confidence intervals for region selection, the excess standardized risk of Free over quadratic extrapolation decreases from about 8.7\% to 0.5\% as $\Gamma$ increases from 10 to 20.

\textbf{Keywords:} zero-noise extrapolation; finite-shot sampling;
adaptive higher-order correction; minimax regret; shrinkage estimation;
ridge regression

\clearpage

\subsection{1. Introduction}\label{introduction}

Zero-noise extrapolation (ZNE) estimates the expectation value of an
observable in an ideal quantum circuit by measuring its response at
multiple noise scale factors and extrapolating to the zero-noise limit
\cite{cai2023qem,temme2017mitigation,li2017variational}. Digital ZNE schemes employing non-integer scale factors offer flexibility in measurement design and have been investigated in quantum computing experiments \cite{giurgica2020digitalzne,majumdar2023digital,kim2023utility}. The utility of ZNE on noisy quantum processors has also been demonstrated experimentally \cite{kandala2019reach}. In partial gate folding, a subset of the logical gates is folded to introduce measurement nodes between the noise scales of the original and fully folded circuits. In randomized
folding schemes, the response averaged over different folding patterns
may exhibit nonzero curvature as a function of the noise scale factor
\cite{giurgica2020digitalzne,he2020identity}. These intermediate scale factors, which may be non-integer, allow more moderate noise amplification and help alleviate signal saturation. However, a narrower range of
noise amplification may limit the ability of finite measurement data to
resolve curvature and amplify curvature estimation uncertainty during
extrapolation \cite{krebsbach2022richardson,majumdar2023digital}. In numerical approximation, the classical
Runge phenomenon also illustrates the influence of node placement on
higher-order polynomial approximation: high-degree interpolation at
equally spaced nodes may exhibit pronounced oscillations near the
endpoints of the interpolation interval \cite{mohammadipour2025directzne}.

Linear extrapolation may introduce model bias by neglecting the
curvature term. Although full quadratic extrapolation can represent a
quadratic noise response, estimating curvature from measurements subject
to sampling fluctuations may increase the statistical variance of the
extrapolated estimate. Whether including curvature improves
extrapolation accuracy therefore depends on both the true curvature and
its estimation uncertainty. When the true curvature is small relative to
its estimation uncertainty, the increase in variance from retaining the
full curvature term may outweigh the reduction in squared bias.
Nevertheless, substantial curvature uncertainty does not imply that
omitting curvature entirely minimizes extrapolation error. Moreover, the
observed statistic used to assess curvature strength is itself subject
to sampling fluctuations, limiting strategies that decide whether to
retain the full curvature term solely on the basis of the observation.
More generally, the sampling overhead of quantum error mitigation is subject to fundamental limitations \cite{takagi2022limits}. Previous studies have sought to improve the statistical performance of ZNE by optimizing noise scale factors, extrapolation orders, and shot allocations \cite{giurgica2020digitalzne,krebsbach2022richardson,mohammadipour2025directzne,prodius2026robust}. In contrast, the present work addresses the choice of correction magnitude under a fixed measurement design, balancing model bias against statistical variance without changing the measurement nodes or shot allocation.

To this end, we propose a region-adaptive higher-order correction method, using the transition from linear to quadratic extrapolation as the principal example. The method characterizes curvature strength through a squared signal-to-noise ratio (SNR) and adjusts the curvature correction weight using a statistic obtained from the same measurement batch. Under a Gaussian reference
model with a quadratic noise response and known measurement covariance,
the mean squared error (MSE) of the intercept estimator decomposes into
a baseline variance and a standardized curvature risk scaled by a factor
determined by the measurement design. This formulation accommodates two classes of correction rules: Bounded restricts the correction weight to the
interval {[}0, 1{]}, so that the corrected curvature estimate lies
between zero and the estimate obtained from the full quadratic fit; Free
retains the nonnegativity constraint but permits amplification of the
estimated curvature magnitude. For each class, the minimum attainable risk when the true curvature SNR is known serves as the oracle benchmark. Relative to this benchmark, the correction strategy minimizes maximum regret over a specified design region. The analysis establishes sufficient conditions for Free to achieve strictly lower risk than Bounded throughout a prespecified region and extends the risk formulation to the joint correction of multiple higher-order terms. In this extension, the
newly introduced terms share a common weight, and their combined
contribution is determined by the difference between the intercepts of
the higher- and lower-order fits. The availability of SNR range information determines how the design region is constructed. When independent noise calibration or a physical response model
provides a reliable SNR range, the region is fixed before measurement.
Otherwise, we invert an equal-tailed test under a noncentral chi-squared
reference model using the observed statistic from the current
measurement batch. The resulting confidence interval for the curvature
SNR serves as the design region for risk optimization.

The evaluation focuses on the risk of the complete estimation procedure under repeated sampling at a fixed true curvature SNR. For the prespecified-region and
confidence-interval-based approaches, the principal comparison methods
are, respectively, fixed curvature ridge regression optimized for the
mean standardized curvature risk over the same design region and
one-dimensional Hoerl--Kennard--Baldwin (HKB)-type shrinkage \cite{hoerl1975hkb}.
Linear and full quadratic extrapolation serve as common baselines for
evaluating the magnitude of risk reduction and the intervals over which
improvement is achieved. Gaussian risk calculations isolate the behavior under known covariance, while finite-shot Pauli simulations assess performance with estimated covariance. Calibrated randomized-folding circuit simulations then evaluate the intercept MSE relative to the ideal expectation value.

\subsection{2. Finite-Shot ZNE}\label{finite-shot-zne}

\subsubsection{2.1 ZNE Response Model}\label{zne-response-model}

Zero-noise extrapolation uses measurements of an observable at different
noise scales and classical fitting to extrapolate its expectation value
to the zero-noise limit. Digital gate folding and identity insertion provide practical approaches to noise scaling \cite{giurgica2020digitalzne,he2020identity,pascuzzi2022efficient}. Digital ZNE is also implemented in the Mitiq software package \cite{larose2022mitiq}. The extrapolation function can be chosen according to the characteristics of the response \cite{endo2018practical}. Denote the
ideal output state by \(\rho_{\mathrm{ideal}}\) and the observable by
\(O\). The target quantity of ZNE is

\[
E_0=\operatorname{Tr}(O\rho_{\mathrm{ideal}}).
\tag{1}
\] Let the dimensionless variable \(\lambda\) denote the noise scale
relative to the original circuit, with \(\lambda=1\) corresponding to
the original noise level and \(\lambda=0\) to the target point of
zero-noise extrapolation \cite{giurgica2020digitalzne}. The physical meaning of the noise
scale depends on the specific noise-scaling procedure. For example,
Koenig et al.~amplify noise by repeating CNOT gates, use inverted
circuits to estimate the error strength of each amplified circuit, and
employ that strength as the extrapolation variable \cite{koenig2024inverted}. The effectiveness of noise scaling may also depend on temporal noise correlations \cite{schultz2022timecorrelated}.

Denote the noise response by \(F(\lambda)\) and the measurement nodes by
\(1\leq\lambda_1<\cdots<\lambda_m\). Because the zero-noise point lies
outside the measurement interval, estimating \(F(0)\) from observations
at a finite set of nodes requires assumptions about the functional
structure or regularity of the response function \cite{giurgica2020digitalzne}. To isolate the
effect of finite-shot sampling on extrapolation accuracy, we assume that
the response model satisfies \(F(0)=E_0\).

\textbf{Noise amplification range and node placement.} Some ZNE
experiments use scale factors close to unity \cite{majumdar2023digital,kim2023utility}. Moderate
noise amplification helps alleviate signal saturation, but, with the
relative node placement fixed, narrowing the sampling interval can
amplify measurement fluctuations more strongly at the zero-noise point
\cite{krebsbach2022richardson}. Adding nodes within the same interval also requires careful
allocation of a fixed total shot budget among the nodes \cite{krebsbach2022richardson,mohammadipour2025directzne}.

Node placement also affects polynomial fitting. For some responses,
high-degree interpolation at equally spaced nodes exhibits the Runge
phenomenon near the ends of the interval, which can be mitigated by
using Chebyshev nodes \cite{mohammadipour2025directzne}. More generally, stable extrapolation of analytic functions depends on the magnitude of observation errors, the regularity of the function, and the extrapolation distance \cite{demanet2019stable}. The choice of noise amplification range
and node placement must therefore account for signal saturation,
extrapolation bias, statistical variance, and the ability to resolve curvature.

\subsubsection{2.2 Finite-Shot
Measurements}\label{finite-shot-measurements}

For a general observable, the variance of the finite-shot sample mean
depends on the variance of a single measurement outcome and the number
of shots. The single-shot variance can be estimated from the first and
second sample moments. For a Pauli observable, whose outcomes are restricted to \(\pm1\), the variance estimator takes a simpler form. Let
\(F_i=F(\lambda_i)\) be the expectation value at node \(\lambda_i\),
\(Y_i\) the sample mean of \(n_i\) readouts, and \(K_i\) the number of
\(+1\) outcomes. When readouts are independent and the response at each
node is stable, \(K_i\) follows a binomial distribution with success
probability \((1+F_i)/2\) for the \(+1\) outcome. The sample mean
\(Y_i\) has expectation \(F_i\). Because the square of a Pauli
measurement outcome is always one, the single-shot variance is
\(1-F_i^2\). Averaging independent readouts reduces the variance by a
factor of \(n_i\) \cite{krebsbach2022richardson}, giving

\[
\operatorname{Var}(Y_i)=\frac{1-F_i^2}{n_i}.
\tag{2}
\] Physical noise affects the expected response \(F_i\), whereas
finite-shot sampling causes \(Y_i\) to fluctuate around \(F_i\). Even
when the shot counts are identical at all nodes, differences in
expectation values can lead to different sample-mean variances. For a fair comparison, all extrapolation methods within a scenario use identical measurement nodes and shot allocations, with total measurement budget
\(N=\sum_i n_i\). Write \(\mathbf Y=(Y_1,\ldots,Y_m)^{\mathsf T}\) and
\(\mathbf F=\mathbb E[\mathbf Y]\), and let
\(\Sigma=\operatorname{Cov}(\mathbf Y)\) denote the observation
covariance. When sampling is independent across nodes, the diagonal
entries of \(\Sigma\) are given by Eq. (2), and the off-diagonal entries
vanish.

For a predetermined weight vector \(\mathbf w\), the mean squared error
(MSE) of the extrapolated estimate
\(\widehat E_w=\mathbf w^{\mathsf T}\mathbf Y\) is

\[
\operatorname{MSE}(\widehat E_w;E_0)
=\bigl(\mathbf w^{\mathsf T}\mathbf F-E_0\bigr)^2
+\mathbf w^{\mathsf T}\Sigma\mathbf w.
\tag{3}
\] The two terms in Eq. (3) are the squared bias relative to the ideal
target \(E_0\) and the statistical variance, respectively. Increasing
the extrapolation order may reduce model bias at the expense of
increased statistical variance. The choice of extrapolation model
therefore requires a bias--variance trade-off to reduce the overall MSE.

Assume that the observation covariance \(\Sigma\) is fixed, known, and
positive definite, and let the fitting weight matrix be
\(W=\Sigma^{-1}\). For Pauli measurements sampled independently at each
node, Eq. (2) yields

\[
W=\operatorname{diag}\left(
\frac{n_1}{1-F_1^2},\ldots,\frac{n_m}{1-F_m^2}
\right).
\] The \(i\)th diagonal entry is the inverse variance of the sample mean
at that node. Thus, residuals at nodes with greater sampling
fluctuations receive smaller weights in the fit.

For a degree-\(d\) polynomial fit, let the full-column-rank design
matrix \(X_d\) have the \(i\)th row
\((1,\lambda_i,\ldots,\lambda_i^d)\). Premultiplying \(\mathbf Y\) and
\(X_d\) by \(W^{1/2}=\Sigma^{-1/2}\) gives \(\widetilde{\mathbf Y}\) and
\(\widetilde X_d\), respectively. For independent nodes, this is
equivalent to dividing the observation and corresponding design-matrix
row at each node by the standard deviation of the sample mean. Applying
ordinary least squares to the transformed data yields the generalized
least-squares (GLS) coefficient estimator for the original problem:

\[
\widehat{\boldsymbol\beta}_d
=(\widetilde X_d^{\mathsf T}\widetilde X_d)^{-1}
\widetilde X_d^{\mathsf T}\widetilde{\mathbf Y}.
\] Since the transformed measurement errors have identity covariance,
the covariance matrix of the coefficient estimator is

\[
\operatorname{Cov}(\widehat{\boldsymbol\beta}_d)
=(\widetilde X_d^{\mathsf T}\widetilde X_d)^{-1}.
\tag{4}
\] The diagonal entries of Eq. (4) give the coefficient-estimation
variances. Let \(\widehat E_L\) and \(\widehat E_Q\) denote the
intercepts of the linear and quadratic fits, respectively, and let
\(\widehat b\) be the estimate of the quadratic coefficient. Both fits
use the same batch of observations and the same covariance weights.

Under the independent sampling conditions of Eq. (2), the joint
distribution of the sample means can be approximated by a multivariate
Gaussian distribution when the expected counts for both outcomes at each
node are sufficiently large. Our theoretical analysis uses a Gaussian
reference model with fixed, known covariance. In practice, the true node
variances are generally unknown and can be estimated from the same batch
of measurement data. For each node with \(n_i>1\) shots, we first
compute \((1-Y_i^2)/(n_i-1)\), apply a prespecified positive floor, and
take the reciprocal as the \(i\)th diagonal entry of the estimated
weight matrix \(\widehat W\).

\subsubsection{2.3 General Response Model and Curvature
Uncertainty}\label{general-response-model-and-curvature-uncertainty}

If the response function admits a power series centered at zero that converges throughout the interval from the zero-noise point to the largest measurement node, then

\[
F(\lambda)=E_0+\sum_{j=1}^{\infty}b_j\lambda^j.
\] For finite-order polynomial extrapolation, the truncated model may
incur approximation error, while finite-shot sampling causes the
measurements to fluctuate around the true response. Increasing the
polynomial degree allows the model to capture more response components,
but the approximation error at the zero-noise point need not decrease
monotonically, and statistical variance may increase \cite{mohammadipour2025directzne}. Taking the
transition from linear to quadratic extrapolation as an example, let
\(F_2\) denote the quadratic truncation and set \(F=F_2\) in the
Gaussian reference model to isolate the effect of finite-shot sampling.

\[
F_2(\lambda)=E_0+a\lambda+b\lambda^2,
\qquad 0\leq\lambda\leq\lambda_m.
\tag{5}
\] Here, \(a\) and \(b\) denote the linear and quadratic coefficients,
respectively, with \(a=b_1\) and \(b=b_2\).

Let \(v_b\) denote the variance of the quadratic coefficient estimator
obtained from Eq. (4), and define the true curvature signal-to-noise
ratio (SNR) as the squared signal-to-noise ratio (rather than the amplitude ratio):

\[
v_b=\operatorname{Var}(\widehat b)>0,
\qquad \Gamma=\frac{b^2}{v_b}.
\tag{6}
\] For \(b\ne0\), the relative standard error of \(\widehat b\) is
\(1/\sqrt{\Gamma}\). Weaker true curvature or greater estimation
variance reduces \(\Gamma\). Under the independent Pauli measurement
conditions of Eq. (2), if the response, nodes, and shot allocation
fractions are fixed, the observation covariance scales as \(N^{-1}\)
with the total number of shots \(N\). Equation (4) gives
\(v_b\propto N^{-1}\), so for fixed nonzero \(b\), \(\Gamma\propto N\).
The curvature SNR thus depends on the measurement design and measurement
budget as well as on the curvature of the noise response.

Under the Gaussian reference model with an exactly quadratic response,
full-column-rank design, and fixed, known positive-definite covariance,
\(\widehat b\) is an unbiased Gaussian estimator of \(b\). The reference
statistic \(T_{\mathrm{ref}}=\widehat b^{\,2}/v_b\) has the distribution
and expectation

\[
T_{\mathrm{ref}}\sim\chi'^2_1(\Gamma),
\qquad \mathbb E[T_{\mathrm{ref}}]=1+\Gamma.
\tag{7}
\] Here, \(\chi'^2_1(\Gamma)\) denotes the noncentral chi-squared
distribution with one degree of freedom and noncentrality parameter
\(\Gamma\). Upon squaring the curvature estimate, the first-order
contributions of the sampling errors cancel in expectation, while the
squared error adds one unit to the expected statistic. Squaring also
produces a right-skewed distribution, particularly in the weak-curvature
regime. For example, when the true curvature is zero, the mean of
\(T_{\mathrm{ref}}\) is one, yet approximately 68\% of observations are
below one; large observations in the right tail raise the mean. In the
weak-curvature regime, a large observed statistic may result from
sampling fluctuations rather than true curvature, affecting the
assessment of curvature strength and the choice of correction magnitude.
The noncentral chi-squared distribution can be used to construct
intervals for curvature inference from this statistic \cite{kent1995noncentral}.

\textbf{Observed statistic and curvature variance estimation.} In
practice, the true variance \(v_b\) of the curvature estimator is
generally unknown. An estimate \(\widehat v_b\) is therefore constructed from the same measurement batch, giving the observed statistic
\(T=\widehat b^{\,2}/\widehat v_b\). Under the independent Pauli
measurement conditions of Eq. (2), if the coefficients \(a_i\) of the
curvature estimator \(\widehat b=\sum_i a_iY_i\) are fixed, each node
has \(n_i>1\) shots, and no variance floor is imposed, then

\[
v_b=\sum_i a_i^2\frac{1-F_i^2}{n_i},
\qquad
\widehat v_b=\sum_i a_i^2\frac{1-Y_i^2}{n_i-1}.
\tag{8}
\] Since each node-level sample-mean variance estimator is unbiased,
\(\widehat v_b\) in Eq. (8) is also unbiased. However, as \(T\) involves
the reciprocal of the variance estimate, sampling fluctuations in the
denominator and its dependence on the numerator may alter the
distribution of the statistic. Related effects of covariance estimation on noncentrality-parameter inference have been investigated in other statistical settings \cite{kang2023noncentral}. For a quadratic fit at three distinct
nodes, the coefficients of the curvature estimator depend only on node
placement and not on the fitting weights. When there are more than three
measurement nodes and an estimated weight matrix \(\widehat W\) is used,
the coefficients of the curvature estimator may themselves depend on the
observations. In this case, the curvature variance estimator obtained by
substituting the estimated weights into Eq. (4) is not necessarily
unbiased. Moreover, imposing a variance floor to avoid a zero variance
estimate may introduce additional bias.

When the probabilities of both outcomes at each node are bounded away
from zero, increasing the number of shots reduces the relative
uncertainty of the variance estimate. When the node expectation values
approach \(\pm1\), the relative estimation error can remain substantial.
Because the variance estimates enter both the polynomial fit and the
observed statistic, their accuracy may affect the effectiveness of
curvature correction.

\subsection{3. Higher-Order Correction}\label{higher-order-correction}

\subsubsection{3.1 Standardized Risk and Sampling
Information}\label{standardized-risk-and-sampling-information}

Using the quadratic truncation of Sec. 2.3 and the design matrix and
fixed, known covariance weights \(W\) of Sec. 2.2, the observations at
the measurement nodes can be expressed as

\[
\mathbf Y=X\boldsymbol\beta+x_2b+\mathbf R+\boldsymbol\varepsilon,
\] where \(X=X_1\) is the linear design matrix,
\(\boldsymbol\beta=(E_0,a)^{\mathsf T}\),
\(x_2=(\lambda_1^2,\ldots,\lambda_m^2)^{\mathsf T}\) is the design
vector for the quadratic term, and \(\boldsymbol\varepsilon\) denotes
measurement errors with zero mean and covariance \(\Sigma\). The vector
\(\mathbf R\) contains the higher-order response contributions not
captured by the quadratic model at the measurement nodes. With the
response and nodes fixed, \(\mathbf R\) is a deterministic model
remainder.

The GLS estimator in Sec. 2.2 gives the intercept weights for the linear fit as
\(\ell^{\mathsf T}=e_1^{\mathsf T}(X^{\mathsf T}WX)^{-1}X^{\mathsf T}W\),
where \(e_1=(1,0)^{\mathsf T}\). The intercept of the linear fit is then
\(\widehat E_L=\ell^{\mathsf T}\mathbf Y\). The normal equations of the
linear and quadratic fits give

\[
\widehat E_Q-\widehat E_L=\kappa\widehat b,
\qquad
\kappa=-\ell^{\mathsf T}x_2.
\] Here, \(\kappa\) describes the effect of the quadratic coefficient on
the extrapolated intercept and is determined jointly by the measurement
nodes and fitting weights.

Let \(V_L\) and \(V_Q\) denote the variances of the linear and quadratic
extrapolated intercepts, respectively, and let
\(\eta_L=\widehat E_L-\mathbb E[\widehat E_L]\) be the random error of
the linear intercept. After the covariance transformation of Sec. 2.2,
the linear intercept and quadratic coefficient are estimated from
components of the measurement data in orthogonal subspaces. Thus,
\(\eta_L\) and \(\widehat b\) are uncorrelated and, under the Gaussian
reference model, independent. By the preceding intercept identity, the
additional statistical variance incurred by full quadratic extrapolation
relative to linear extrapolation is

\[
V_Q-V_L=\kappa^2v_b.
\] This additional variance arises from the statistical uncertainty of
the quadratic coefficient estimate and is propagated to the extrapolated
result through the intercept correction coefficient \(\kappa\). A fixed
response remainder may change the expectations of the estimators, but
the intercept and variance identities above remain valid.

To control this additional variance, the proposed method introduces a curvature correction weight \(\gamma(T)\), determined by the observed statistic \(T\), and replaces the quadratic coefficient estimate with \(\gamma(T)\widehat b\). Bounded correction requires
\(0\leq\gamma(T)\leq1\), allowing shrinkage of the curvature estimate
toward zero. Free correction requires \(\gamma(T)\geq0\) and also
permits amplification of the curvature estimate without changing its
sign. The corresponding extrapolated intercept is

\[
\widehat E_\gamma=\widehat E_L+\kappa\gamma(T)\widehat b.
\] For a fixed correction weight \(\gamma(T)\equiv c\) with
\(c\in[0,1]\), \(c=0\) and \(c=1\) correspond to linear and full
quadratic extrapolation, respectively, while intermediate values
correspond to different degrees of curvature shrinkage. This
fixed-proportion shrinkage corresponds to the regularization mechanism
of ridge regression \cite{hoerl1970ridge}. Adding a squared penalty \(\tau b^2\) on
the quadratic coefficient alone to the weighted least-squares objective,
while leaving the intercept and linear coefficient unpenalized, yields
the curvature shrinkage factor \(c=(1+\tau v_b)^{-1}\), where
\(\tau\geq0\) is the regularization parameter. As \(\tau\) increases,
\(c\) decreases from one toward zero, and the extrapolated estimate
moves from full quadratic toward linear extrapolation.

When a higher-order response remainder is present, define the effective
curvature \(b_{\mathrm{eff}}=\mathbb E[\widehat b]\) as the quadratic
coefficient obtained by fitting the true expectation values at the
nodes. In this case, \(b_{\mathrm{eff}}\) may differ from the quadratic
coefficient \(b\) in the response expansion. Let
\(\mu_{\mathrm{eff}}=b_{\mathrm{eff}}/\sqrt{v_b}\). Under the Gaussian
reference model with fixed, known covariance, \(T_{\mathrm{ref}}\) still
follows a noncentral chi-squared distribution with one degree of freedom
and noncentrality parameter
\(\Gamma_{\mathrm{eff}}=\mu_{\mathrm{eff}}^2\).

Under the Gaussian reference model with an exactly quadratic response,
\(\mathbf R=0\). Define the true standardized curvature
\(\mu=b/\sqrt{v_b}\) and standardized observation
\(Z=\widehat b/\sqrt{v_b}\sim N(\mu,1)\). The reference statistic
defined in Sec. 2.3 then satisfies \(T_{\mathrm{ref}}=Z^2\). Let
\(\delta(Z)=Z\gamma(Z^2)\) denote the corrected standardized curvature
estimate. Using the intercept error decomposition
\(\widehat E_\gamma-E_0=\eta_L+\kappa[\gamma(T_{\mathrm{ref}})\widehat b-b]\),
we obtain

\[
\operatorname{MSE}(\widehat E_\gamma;E_0)
=V_L+(V_Q-V_L)r_\delta(\Gamma),
\] \[
r_\delta(\Gamma)
=\mathbb E_\mu[(\delta(Z)-\mu)^2].
\] Here, \(r_\delta(\Gamma)\) is the standardized curvature risk. Since
the correction weight depends only on the squared statistic,
\(\delta(Z)\) is an odd function and its risk is invariant under a sign
change of the true standardized curvature \(\mu\). The risk can
therefore be parameterized by the curvature SNR \(\Gamma=\mu^2\). For a
given measurement design with \(V_Q>V_L\), neither \(V_L\) nor
\(V_Q-V_L\) changes with the correction rule. At a fixed true parameter,
minimizing the intercept MSE thus reduces to minimizing a
one-dimensional standardized curvature risk. If the same baseline
variance and positive variance increment are held fixed throughout a
design region, minimization of maximum risk regret and minimization of
the corresponding maximum intercept-MSE regret are also equivalent. When
the variance increment varies across the region, the intercept-MSE
regret must instead be weighted by that increment.

If the response contains a remainder but the full quadratic intercept
remains unbiased, \(\Gamma\) in the preceding expression can be replaced
by \(\Gamma_{\mathrm{eff}}\). If full quadratic extrapolation has
intercept model bias \(B_Q=\mathbb E[\widehat E_Q]-E_0\), the intercept
MSE contains additional terms representing the squared model bias and
its interaction with the bias of curvature correction. The ordering of
standardized curvature risks may then differ from that of intercept
MSEs; the detailed decomposition is given in Appendix C.

\subsubsection{3.2 Bias--Variance Trade-Off Between Linear and Quadratic
Extrapolation}\label{biasvariance-trade-off-between-linear-and-quadratic-extrapolation}

Under the quadratic response model, full quadratic extrapolation is
unbiased, and its intercept MSE is therefore \(V_Q\). Using the
intercept identity of Sec. 3.1, linear extrapolation omits the quadratic
term and incurs bias \(-\kappa b\). Since the additional variance is
\(V_Q-V_L=\kappa^2v_b\), the squared bias \(\kappa^2b^2\) of linear
extrapolation can be expressed as \(\Gamma(V_Q-V_L)\). Hence,

\[
\operatorname{MSE}(\widehat E_L;E_0)
=V_L+\Gamma(V_Q-V_L).
\tag{9}
\] When \(V_Q>V_L\), \(\Gamma\) is the ratio of the squared bias removed
by quadratic extrapolation to the additional variance it introduces.
Linear extrapolation has lower MSE when \(\Gamma<1\), whereas quadratic
extrapolation has lower MSE when \(\Gamma>1\). Their MSEs coincide at
\(\Gamma=1\). In practice, the true \(\Gamma\) is unknown, and the
correction magnitude must be determined from the available curvature
information. A related finite-shot bias--variance boundary has been investigated for fixed Richardson extrapolation relative to unmitigated estimation \cite{scavino2026finiteshot}. The boundary derived here instead concerns nested polynomial fits under a common measurement design.

\subsubsection{3.3 Fixed-Proportion and Observation-Dependent Oracle
Correction}\label{fixed-proportion-and-observation-dependent-oracle-correction}

Within the framework of Sec. 3.1, consider first a correction weight
that does not depend on the observation, namely \(\gamma(T)\equiv c\),
where \(c\in[0,1]\) is a fixed correction proportion specified before
measurement. The corrected standardized curvature estimate is
\(\delta(Z)=cZ\), with standardized risk

\[
r_c(\Gamma)=c^2+(1-c)^2\Gamma.
\] The first term represents the statistical variance introduced by
curvature correction, and the second is the residual squared bias after
partial curvature correction. Increasing the correction proportion
reduces squared bias but increases statistical variance. When the true
curvature SNR \(\Gamma\) is known, minimizing this risk gives the
optimal fixed correction proportion

\[
c_{\mathrm{or}}(\Gamma)=\frac{\Gamma}{1+\Gamma}.
\] The optimal fixed correction proportion thus increases with the true
curvature SNR and approaches full quadratic correction in the
strong-curvature limit. In practice, however, the true \(\Gamma\) is
unknown, so this optimal proportion cannot be determined directly.
Substituting the observed statistic \(T\) for the true \(\Gamma\) yields
the correction weight \(\gamma(T)=T/(1+T)\), which has the one-dimensional Hoerl--Kennard--Baldwin (HKB)-type shrinkage form \cite{hoerl1975hkb} for standardized curvature estimation. Because
\(T\) fluctuates under repeated sampling, the correction weight is
itself random, and its risk must be evaluated for the complete
estimation rule rather than inferred directly from the fixed-proportion
risk formula.

Fixed-proportion correction applies the same weight to all observations.
Allowing the correction weight to vary with the observation may further
reduce risk even when the true curvature SNR is known. To determine the
minimum attainable risk in this class of rules, consider the case in
which the true curvature magnitude \(\sqrt{\Gamma}\) is known but its
sign is unknown. Because the standardized curvature estimator defined in
Sec. 3.1 is odd, its risk depends only on the magnitude of the true
standardized curvature and not on its sign. An auxiliary model can therefore assign equal probability weights to the two signs without changing the risk of an odd rule. With \(\phi\) denoting the
standard normal density, the density of the standardized observation
\(Z\) under this equally weighted mixture model is

\[
f_\Gamma(z)=\frac{\phi(z-\sqrt{\Gamma})+\phi(z+\sqrt{\Gamma})}{2}.
\] For \(\Gamma>0\) and \(z\ne0\), the observation densities
corresponding to the two signs give the conditional probability that the
true curvature and the observation have the same sign as
\([1+\exp(-2\sqrt{\Gamma t})]^{-1}\), where \(t=z^2\). Thus, for a given
true magnitude, larger observed magnitudes provide stronger evidence
that the observed sign is correct.

Given the observation \(Z=z\), the curvature estimate that minimizes
conditional squared-error loss is

\[
\eta_\Gamma(z)=\sqrt{\Gamma}\tanh(\sqrt{\Gamma}\,z)
{=z+\frac{f'_\Gamma(z)}{f_\Gamma(z)}}.
\] The second equality is Tweedie's formula for a unit-variance Gaussian
model \cite{efron2011tweedie}. For a positive observation, if the density increases
with the observed value, then \(\eta_\Gamma(z)>z\), corresponding to
amplification of the observed magnitude. A negative density derivative
leads to shrinkage, while a zero derivative leaves the observation
unchanged.

For \(z>0\), Free permits any nonnegative corrected curvature estimate,
so its oracle estimate is \(\eta_\Gamma(z)\). Bounded restricts the
corrected estimate to \([0,z]\), yielding the oracle estimate
\(\min\{z,\eta_\Gamma(z)\}\). The estimates for negative observations
follow by odd symmetry. Denote the minimum standardized risks of the two
oracle rules by \(o_F(\Gamma)\) and \(o_B(\Gamma)\), respectively.

The equally weighted mixture density satisfies
\(f_\Gamma''(0)=(\Gamma-1)f_\Gamma(0)\). For \(\Gamma>0\), the density
score \(\eta_\Gamma(z)-z\) is strictly concave on the positive
half-axis, vanishes at zero with derivative \(\Gamma-1\), and tends to
negative infinity as \(z\) increases. For \(0<\Gamma\le1\), the density
decreases on the positive half-axis and has a unique mode at zero. For
\(\Gamma=0\), it is the standard normal density. For \(\Gamma>1\), the
density initially increases and subsequently decreases on the positive
half-axis, yielding two symmetric modes. Thus, \(\Gamma=1\) marks both
the equality of linear and quadratic extrapolation risks and the
threshold above which the Free oracle can amplify the observed
magnitude.

The inequality \(\tanh x\leq x\) (\(x\geq0\)) implies
\(\eta_\Gamma(z)\leq\Gamma z\) for \(z>0\). Hence, when \(\Gamma\leq1\),
the Free oracle already satisfies the Bounded constraint, and the two
classes have identical minimum standardized risks. When \(\Gamma>1\),
relaxing the upper bound on the correction weight can further reduce
oracle risk. The equality of the minimum risks for \(\Gamma\leq1\) concerns the oracle rules with known true curvature SNR. In practice, the true \(\Gamma\) is unknown,
and the correction rule must account for the risks associated with a
range of possible curvature SNRs. If this range also includes values
\(\Gamma>1\), the difference in the constraints of the two classes may
affect the entire correction function. Consequently, Bounded and Free
may give different curvature estimates even when the true \(\Gamma\) is
less than one.

For any odd Free rule with finite risk, the conditional mean
decomposition under squared-error loss gives

\[
r_\delta(\Gamma)-o_F(\Gamma)
=\int_{\mathbb R}[\delta(z)-\eta_\Gamma(z)]^2 f_\Gamma(z)\,dz.
\] Under the auxiliary equally weighted sign-mixture model, \(\mu\) is
treated as a random variable taking the values \(\pm\sqrt{\Gamma}\). The
conditional expectation of \(\eta_\Gamma(Z)-\mu\) given \(Z\) is
therefore zero, and the cross term in the squared loss vanishes. Thus,
the regret of a Free rule is the squared distance between its corrected
estimate and the oracle estimate, integrated against the observation
density. For Bounded, the benchmark is the risk of its own projected
oracle, so the corresponding weighted squared distance between that
projected estimate and \(\eta_\Gamma\) must be subtracted from this
expression.

\subsubsection{3.4 Joint Correction and Resolvability of Higher-Order
Terms}\label{joint-correction-and-resolvability-of-higher-order-terms}

Consider two full-rank nested polynomial fits of degrees \(p<q\) using
the same measurement nodes and covariance weights. As in the single-term
analysis of Sec. 3.1, taking degree \(q\) as the highest degree of the
reference response, the observation model can be written as

\[
\mathbf Y=X_L\boldsymbol\beta_L+
X_H\boldsymbol b_H+\boldsymbol\varepsilon,
\] where \(X_L\) and \(X_H\) are the design matrices for the lower-order
model and the newly introduced higher-order terms, respectively, and
\(\boldsymbol\beta_L\) and \(\boldsymbol b_H\) are the corresponding
coefficient vectors. Let \(\ell\) denote the intercept weights of the
lower-order fit and set
\(\boldsymbol\kappa^{\mathsf T}=-\ell^{\mathsf T}X_H\). The difference
between the intercepts of the full and lower-order fits is

\[
\Delta\widehat E_H
=\boldsymbol\kappa^{\mathsf T}\widehat{\boldsymbol b}_H.
\] Denote this intercept difference by
\(\widehat S=\widehat E_q-\widehat E_p=\Delta\widehat E_H\), with
expectation \(S=\mathbb E[\widehat S]\) and variance
\(v_S=\operatorname{Var}(\widehat S)\).

Under the Gaussian reference model with fixed, known covariance, this
intercept increment is independent of the random error of the
lower-order intercept. Let \(\Sigma_H\) denote the covariance matrix of
the higher-order coefficient estimates. The SNR associated with the
total correction to the intercept from the higher-order terms is

\[
\Gamma_H=
\frac{(\boldsymbol\kappa^{\mathsf T}\boldsymbol b_H)^2}
{\boldsymbol\kappa^{\mathsf T}\Sigma_H\boldsymbol\kappa},
\] where the denominator must be positive. Although the higher-order
coefficient estimates may be statistically correlated, their combined
contribution to the intercept remains a one-dimensional random variable.
When the higher-order terms share a common correction weight that
depends only on the square of the standardized total intercept
increment, the joint correction again reduces to the one-dimensional
standardized risk optimization problem in Sec. 3.1.

In the presence of a model remainder, \(S\) and \(v_S\) still represent
the signal and sampling variance of the total intercept increment. Under
the Gaussian reference model with fixed, known covariance,
\(\widehat S\) is a Gaussian estimator. When \(v_S>0\), define the
standardized increment \(Z_S=\widehat S/\sqrt{v_S}\), with the
associated SNR and reference statistic given by

\[
\Gamma_S=\frac{S^2}{v_S},\qquad T_{\mathrm{ref}}=\frac{\widehat S^2}{v_S}\sim\chi'^2_1(\Gamma_S).
\] With a common weight, the corrected intercept is
\(\widehat E_\gamma=\widehat E_p+\gamma(T)\widehat S\). When the
variance is known, take \(T=T_{\mathrm{ref}}\); in practice, the
corresponding variance estimate may be substituted. If the higher-order
intercept is unbiased, the intercept MSE can be written as
\(V_p+v_S r_\delta(\Gamma_S)\), where \(V_p\) is the variance of the
lower-order intercept. If the higher-order fit still incurs intercept
model bias, the bias and its interaction term in Appendix C must be
included. This one-dimensional reduction applies to the total intercept
increment and a single shared weight. Assigning a separate weight to
each coefficient entails a multidimensional risk problem.

For sequentially introduced higher-order terms, take degree \(j\) as the
highest degree of the reference response in each comparison. The
resolvability of the degree-\(j\) coefficient depends on the component
of its design vector outside the lower-order design space. Consider
nodes \(\lambda_i=1+h\xi_i\), with fixed relative positions \(\xi_i\)
and \(h>0\) controlling the node spacing. In the expansion of
\(\lambda_i^j\), all terms of degree below \(j\) can be absorbed into
the lower-order design space, leaving a component proportional to
\(h^j\). Provided the design matrix has full column rank and the
eigenvalues of \(N\Sigma\) have a positive lower bound and a finite
upper bound independent of \(N\) and \(h\), the variance of the
degree-\(j\) coefficient estimator and its SNR can be expressed as

\[
v_{b_j}=\frac{C_j}{Nh^{2j}},
\qquad
\Gamma_j=\frac{Nb_j^2h^{2j}}{C_j},
\] where \(C_j\) is a positive factor determined by the relative node
placement and normalized measurement covariance, with upper and lower
bounds independent of \(N\) and \(h\). As the node spacing decreases,
the amplification of coefficient estimation variance grows in order of
magnitude with the polynomial degree. Thus, for a fixed measurement
budget and comparable coefficient magnitudes, closely spaced measurement
nodes may result in lower SNRs for higher-order terms, limiting the
improvements in extrapolation accuracy attainable by increasing the
extrapolation order.

\subsection{4. Regional Correction
Design}\label{regional-correction-design}

\subsubsection{4.1 Regional Minimax-Regret
Optimization}\label{regional-minimax-regret-optimization}

Let \(I=[A,B]\), with \(0\leq A<B\), denote the design region for the
unknown true SNR, denoted by \(\Gamma\) in the quadratic example and \(\Gamma_S\) for joint higher-order correction (Sec. 3.4).

For each correction class \(M\in\{B,F\}\), let \(\mathcal D_M\) denote
its admissible odd correction rules. Using the class-specific oracle risk \(o_M(\Gamma)\) defined in Sec. 3.3, the regional minimax-regret criterion is \cite{berger1985decision,lehmann1998point,eldar2004regret}:

\[
V_M(I)=\inf_{\delta\in\mathcal D_M}
\sup_{\Gamma\in I}
\left\{r_\delta(\Gamma)-o_M(\Gamma)\right\}.
\] The objective minimizes the largest excess risk of a single
correction rule relative to its class-specific oracle across the design
region. In contrast to minimax risk, minimax regret accounts for
variation in the attainable risk with the true SNR.

Bounded and Free are optimized against their respective oracle risks and
compared on the same standardized risk scale. Translation to intercept
MSE is subject to the covariance, model-bias, and variance-scale
conditions in Secs. 3.1 and 3.4.

For a finite candidate set \(G=\{g_1,\ldots,g_K\}\subset I\), define

\[
R_i(\delta)=r_\delta(g_i)-o_M(g_i).
\] The maximum regret can equivalently be expressed as the maximum of a
weighted regret over the probability simplex \(\Delta_K\). By Sion's
minimax theorem \cite{sion1958minimax} and the attainment results established in
Appendix C,

\[
\min_{\delta\in\mathcal D_M}\max_i R_i(\delta)
=
\max_{\boldsymbol\pi\in\Delta_K}
\min_{\delta\in\mathcal D_M}
\sum_{i=1}^{K}\pi_iR_i(\delta).
\] For fixed weights \(\boldsymbol\pi\), the oracle risks are
independent of the correction action. The optimal Free action is
therefore given by the weighted conditional mean

\[
d_{\boldsymbol\pi}(z)=
\frac{
\sum_{i=1}^{K}\pi_i f_{g_i}(z)\eta_{g_i}(z)
}{
\sum_{i=1}^{K}\pi_i f_{g_i}(z)
}.
\] For \(z>0\), the corresponding Bounded action is

\[
d_{\boldsymbol\pi}^{B}(z)
=\min\{z,d_{\boldsymbol\pi}(z)\}.
\] The actions on the negative half-axis follow from odd symmetry. The
dual weights are determined by balancing the regrets at different
candidate SNR values rather than by specifying a physical prior
distribution of the curvature. This finite-support approach is related to numerical methods for determining discrete least favorable prior distributions in statistical decision theory \cite{kempthorne1987priors}.

Optimality on a finite candidate set does not establish optimality over
the continuous region. For any finitely supported dual distribution, its
exact minimum weighted regret is a lower bound on the continuous
minimax-regret value. Our numerical procedure optimizes the candidate
weights and selected support locations, searches for sign changes of the
regret derivative on a grid in \(\sqrt{\Gamma}\), and compares the
located stationary points with the endpoints. When a larger regret is
identified, its parameter value may be added to the candidate set and
the weights reoptimized. The difference between the largest regret located numerically and the dual lower bound serves as an accuracy diagnostic. A rigorous continuous-region certificate additionally requires control of missed extrema, quadrature error, and optimization error.

Let \(d^\star_{M,I}\) denote the selected regional correction action.
Its correction weight is

\[
\gamma^\star_{M,I}(t)
=\frac{d^\star_{M,I}(\sqrt t)}{\sqrt t},
\qquad t>0.
\] At zero observation the correction is zero. We evaluate the
continuous action given by the weighted conditional mean or its Bounded
projection, rather than an arbitrary almost-everywhere equivalent
modification. A prespecified region requires only one correction
function; for observation-dependent regions, the weights at the
corresponding observations may be tabulated in advance.

\subsubsection{4.2 Risk Bounds and Selection of Correction
Classes}\label{risk-bounds-and-selection-of-correction-classes}

Regional correction depends on both the location and width of the design
region. Narrow regions constrain the possible curvature magnitude more
strongly; wide regions require the rule to accommodate a greater range
of true parameter values.

\textbf{Risk bounds for regions near zero.}

Consider a design region \(I=[0,W]\), where \(W\) denotes its width. Let
\(r_W(\Gamma)\) be the standardized risk of an exact regional
minimax-regret rule in either correction class. Define the lower
boundary of its advantage over linear extrapolation by

\[
a(W)=\inf\{\Gamma\in[0,W]:
r_W(\Gamma)<\Gamma\}.
\] For \(0<W\leq1\), the oracle actions satisfy the Bounded constraint
throughout the region. Projecting a Free rule onto the range of these
oracle actions cannot increase its regret at any point, so the two
regional optimization problems have the same optimal value (Appendix A).

\textbf{Proposition 1.} For \(0<W\leq1\), both regional correction
classes strictly outperform linear extrapolation whenever
\(W/2<\Gamma\leq W\). If \(W\leq0.1\), their standardized risk satisfies

\[
\left|
r_W(\Gamma)-\Gamma-
\left(\frac{W^2}{4}-W\Gamma\right)
\right|
\leq4W^3,
\qquad 0\leq\Gamma\leq W.
\tag{10}
\] The term \(W^2/4\) represents the leading risk cost introduced by
curvature correction at zero curvature, whereas \(W\Gamma\) represents
the leading benefit of correcting a nonzero curvature.

Consequently, the lower boundary of the advantage region satisfies

\[
\begin{aligned}
\max\{0,W/4-4W^2\}
&\leq a(W)\\
&\leq\min\{W/2,W/4+4W^2\}.
\end{aligned}
\tag{11}
\] Thus, as \(W\to0\),

\[
a(W)=\frac W4+O(W^2).
\] For a target SNR \(\Gamma_0\in(0,W]\), a sufficient condition for a
strict improvement over linear extrapolation is

\[
W\leq0.1,\qquad
W<\frac{\sqrt{1+256\Gamma_0}-1}{32}.
\] The proof is given in Appendix A.

Narrowing the design region can therefore extend the benefit of
curvature correction to weaker curvature. However, the magnitude of the
improvement also decreases as the region becomes narrower. For a fixed
relative location \(\Gamma=uW\), where \(1/4<u\leq1\), Eq. (10) gives
the relative risk reduction

\[
\frac{\Gamma-r_W(\Gamma)}{\Gamma}
=
W\left(1-\frac{1}{4u}\right)+O(W^2).
\] The fixed curvature ridge rule that minimizes uniformly averaged risk
over the same region has an improvement boundary of \(W/(4+W)\), with
the same leading-order behavior \(W/4\). Improvement at very weak
curvature therefore requires reliable information that confines the SNR
to a sufficiently narrow range.

\textbf{Sufficient conditions for selecting Free correction.}

The Free class allows amplification of the observed curvature magnitude
and can therefore achieve a lower oracle risk than the Bounded class
when \(\Gamma>1\). However, the two regional optimization problems use
different oracle risks, so a lower Free oracle risk alone does not
guarantee a lower risk for the resulting regional rule.

Let \(\kappa_*\) be the unique positive solution of

\[
\kappa_*\tanh\kappa_*=1,
\] with \(\kappa_*\approx1.19967864\). Using the Free oracle action
associated with the midpoint of the amplitude interval as an admissible
regional rule gives the following upper bound on the optimal maximum
regret:

\[
V_F(I)\leq C_*(A,B),
\] where

\[
C_*(A,B)=
\frac{\kappa_*^2}{4}
(\sqrt B-\sqrt A)^2.
\] Since \(\kappa_*<6/5\), a slightly more conservative bound is

\[
C_{6/5}(A,B)=
\frac9{25}(\sqrt B-\sqrt A)^2.
\] The bound depends on the width of the standardized amplitude interval
rather than directly on the width of the squared-SNR interval.

To compare the two correction classes, let \(H_I\) be a uniform lower
bound on the oracle risk difference \(o_B(\Gamma)-o_F(\Gamma)\) over
\(I\). For \(A>1\), define

\[
v=\sqrt A-1,\qquad
e=2\sqrt B\exp(-2\sqrt A).
\] A valid lower bound is

\[
H_I=\int_0^v(u-e)_+^2\phi(u)\,du,
\] where \((x)_+=\max(x,0)\) and \(\phi\) is the standard normal
density. The integral uses the portion of the positive observation axis
at or above one; its closed form is given in Appendix D. For \(A\leq1\),
set \(H_I=0\), since the two oracle risks coincide at some point in the
region.

For an exact regional Free rule, these bounds imply

\[
r_B(\Gamma)-r_F(\Gamma)
\geq H_I-C_*(A,B),
\qquad \Gamma\in I,
\] where \(r_B\) and \(r_F\) denote the risks of the corresponding
regional rules.

\textbf{Proposition 2 (H--C criterion).} If

\[
H_I>C_*(A,B),
\] the regional Free rule has strictly lower standardized risk than the
regional Bounded rule at every SNR value within the design region.

The same conclusion follows from \(H_I>C_{6/5}(A,B)\). If the
implemented Free rule has a verified additional maximum regret of at
most \(\varepsilon\), use \(H_I>C_*+\varepsilon\). Appendix D
establishes the analytical bounds.

An alternative endpoint-based criterion is available for \(A\geq1\). Let
\(a=\sqrt A\) and \(w=\sqrt B-\sqrt A\), and define

\[
J(A,B)=
\frac12-\frac{w^2}{4}
-(9a+2w)\phi(a)-\Phi(-a).
\] For the exact regional Free rule,

\[
r_B(\Gamma)-r_F(\Gamma)\geq J(A,B),
\qquad \Gamma\in I.
\] Hence, \(J(A,B)>0\) is another sufficient condition for selecting
Free correction (Appendix D). For a numerical Free rule with a verified
optimization error of at most \(\varepsilon\), the corresponding
condition is \(J(A,B)>\varepsilon\).

Neither criterion is necessary for Free dominance. If neither is
satisfied, direct comparison of the regional risk functions remains
possible; a strict region-wide dominance claim requires adequate control
of numerical errors.

These guarantees apply to a common rule designed for a fixed region
under the known-covariance Gaussian reference model.

\subsubsection{4.3 Correction over Prespecified
Regions}\label{correction-over-prespecified-regions}

Independent noise characterization, proxy circuits, or physical response
models may constrain the true SNR before the current measurement batch
is collected \cite{majumdar2023digital,vandenberg2023paulilindblad}.

For the joint correction of multiple higher-order terms, suppose that
the magnitude of the intercept increment satisfies \(|S|\leq S_{\max}\)
and its estimation variance satisfies \(v_S\geq v_{\min}>0\). A valid
design region is then

\[
I=\left[0,\frac{S_{\max}^2}{v_{\min}}\right].
\] In the quadratic example, the corresponding region can be constructed
from an upper bound \(b_{\max}\) on the curvature magnitude and a
positive lower bound \(v_{\min}\) on its estimation variance:

\[
I=\left[0,\frac{b_{\max}^2}{v_{\min}}\right].
\] If the curvature and variance bounds hold with probabilities of at
least \(1-\alpha_b\) and \(1-\alpha_v\), respectively, the union bound
ensures that the constructed region contains the true SNR with
probability of at least \(1-\alpha_b-\alpha_v\).

\textbf{Example: design-region construction from a physical response
model.}

Consider the quadratic response

\[
F(\lambda)=E_0(1-\epsilon\lambda)^2,
\] where \(\epsilon\) is an effective noise attenuation parameter. The
quadratic coefficient is \(b=E_0\epsilon^2\).

Suppose that independent characterization provides the bounds
\(|E_0|\leq q<1\) and \(0\leq\epsilon\leq\epsilon_{\max}\leq1/3\). The
curvature magnitude is then bounded by \(q\epsilon_{\max}^2\).

For three measurement nodes at \(\lambda=1,2,3\), the quadratic
coefficient is

\[
b=\frac{F(1)-2F(2)+F(3)}{2}.
\] The corresponding estimator is obtained by replacing the response
values with the measured sample means. Under the assumed parameter
bounds, all three expectation values satisfy \(|F_i|\leq q\). With
independent Pauli measurements and a total measurement budget \(N\)
allocated equally among the three nodes, Eq. (2) gives

\[
v_b\geq v_{\min}
=\frac{4.5(1-q^2)}{N}.
\] Combining the curvature and variance bounds yields

\[
0\leq\Gamma\leq
\frac{Nq^2\epsilon_{\max}^4}
{4.5(1-q^2)}.
\] For example, with \(N=24{,}000\) and \(q=\sqrt3/2\), different upper
bounds on the attenuation parameter lead to the following design
regions.

\textbf{Example SNR design regions from independent response bounds.}

\begin{longtable}[]{@{}rr@{}}
\toprule\noalign{}
Upper bound \(\epsilon_{\max}\) & Curvature SNR design region \\
\midrule\noalign{}
\endhead
\bottomrule\noalign{}
\endlastfoot
0.06 & {[}0, 0.2074{]} \\
0.08 & {[}0, 0.6554{]} \\
0.10 & {[}0, 1.6000{]} \\
0.12 & {[}0, 3.3178{]} \\
\end{longtable}

The resulting SNR region depends on both the physical response and the
measurement budget. With the same physical parameter bounds, increasing
the measurement budget improves the precision of curvature estimation and increases
the upper bound on the curvature SNR.

This example constructs a region containing zero. To establish a
strictly positive lower endpoint, a positive lower bound on the
curvature magnitude and a finite upper bound on its estimation variance
are additionally required.

Given the design region, the correction function is constructed using Sec. 4.1, with the class selected according to Sec. 4.2: Free is used when region-wide superiority is supported; otherwise, Bounded is the default.

The region and correction function remain fixed across subsequent
measurement batches; only the weight evaluated at the observed statistic
changes. The regional risk guarantees apply under the Gaussian reference
assumptions whenever the true SNR belongs to the design region.

\subsubsection{4.4 Confidence-Interval-Based Adaptive
Correction}\label{confidence-interval-based-adaptive-correction}

When independent SNR range information is unavailable, the current measurement data provide the basis for constructing the design region. Consequently, both the region and the evaluated correction weight are observation-dependent.

\textbf{Confidence-region construction.}

Let \(G_\Gamma(t)\) denote the cumulative distribution function of the
noncentral chi-squared reference statistic \(T_{\mathrm{ref}}\) with one
degree of freedom and noncentrality parameter \(\Gamma\). For a nominal
confidence level \(\ell\in(0,1)\), define

\[
\alpha_\ell=\frac{1-\ell}{2}.
\] For an observed statistic \(t\), the confidence region is constructed
by inverting the equal-tailed test under the reference distribution
\cite{kent1995noncentral}:

\[
I_\ell^0(t)=
\{\Gamma\geq0:
\alpha_\ell\leq G_\Gamma(t)\leq1-\alpha_\ell\}.
\] The observed value is held fixed while candidate true SNR values are
tested for compatibility with it.

For fixed \(t>0\), \(G_\Gamma(t)\) decreases with \(\Gamma\). If the
inversion set is nonempty, its upper endpoint solves
\(G_\Gamma(t)=\alpha_\ell\). Its lower endpoint is zero when
\(G_0(t)\leq1-\alpha_\ell\); otherwise, it solves
\(G_\Gamma(t)=1-\alpha_\ell\).

When \(G_0(t)<\alpha_\ell\), the inversion set is empty. We then use the
image, under squaring, of the usual unit-variance normal mean confidence
interval centered at the observed signed standardized curvature. The
image is invariant to the sign of the observation and can be written as

\[
I_{\mathrm{fallback}}(t)=
\left[
(\max\{0,\sqrt t-q_\ell\})^2,
(\sqrt t+q_\ell)^2
\right],
\] where

\[
q_\ell=\Phi^{-1}\left(\frac{1+\ell}{2}\right).
\] The final design region is

\[
I_\ell(t)=
\begin{cases}
I_\ell^0(t),& I_\ell^0(t)\ne\varnothing,\\
I_{\mathrm{fallback}}(t),&\text{otherwise}.
\end{cases}
\] If the resulting region consists of a single SNR value, the
corresponding class-specific oracle action is used directly.

Under the known-variance Gaussian reference model, the probability
integral transform \(G_\Gamma(T_{\mathrm{ref}})\) is uniform on
\([0,1]\) for each fixed true \(\Gamma\). The original equal-tailed
inversion thus has exact coverage \(\ell\). The fallback adds candidate
values only when the original set is empty, so the completed region has
coverage of at least \(\ell\).

For finite-shot Pauli measurements, we invert the same reference
distribution using \(T=\widehat b^2/\widehat v_b\). Actual coverage may
differ from the nominal level because of finite-count effects and
variance estimation.

\textbf{Observation-dependent correction and its complete risk.}

The correction class \(M\) and confidence level \(\ell\) are specified
before measurement. For each observed statistic \(t\), the regional
correction function is determined over \(I_\ell(t)\), and its weight is
evaluated at the same observation. The resulting adaptive weight is

\[
h_{M,\ell}(t)=
\gamma^\star_{M,I_\ell(t)}(t).
\] In the known-variance Gaussian reference model, the complete
standardized risk is therefore

\[
r_{M,\ell}(\Gamma)=
\mathbb E_\mu
\left[
\left(
Zh_{M,\ell}(Z^2)-\mu
\right)^2
\right].
\] The same observation determines both the region and the correction in
each realization. The expectation therefore averages these two steps
jointly.

Coverage measures how often the selected region contains the true SNR,
not the risk of the complete estimator. The fixed-region risk guarantees
of Sec. 4.2 do not directly transfer to the observation-dependent
procedure.

\textbf{Influence of the confidence level.}

Increasing the confidence level generally enlarges the range of
candidate SNR values. Although it increases the nominal coverage of the
unmodified inversion, the resulting change in the correction function
need not reduce estimation risk.

To characterize the risk improvement of Free correction, let
\(r_\ell(\Gamma)=r_{F,\ell}(\Gamma)\). Since linear and quadratic
extrapolation have standardized risks \(\Gamma\) and \(1\),
respectively, define the strict advantage set

\[
\mathcal A_\ell=
\{\Gamma\geq0:
r_\ell(\Gamma)<\min(\Gamma,1)\}.
\] If \(r_\ell(1)<1\), continuity of the risk implies that the estimator
strictly outperforms both extrapolation baselines in a neighborhood of
\(\Gamma=1\). In the strong-curvature regime, however, its advantage
over quadratic extrapolation is determined by the sign of
\(r_\ell(\Gamma)-1\). These two types of improvement need not belong to
the same connected advantage interval.

The strong-curvature behavior of Free correction is related to classical
bounded-normal-mean estimation. As the observed standardized amplitude
\(m=\sqrt t\) increases, the endpoints of the amplitude interval
obtained by noncentral chi-squared inversion approach those of

\[
[m-q_\ell,m+q_\ell].
\] After translation by \(-m\), the interval approaches
\([-q_\ell,q_\ell]\). In this limit, sign uncertainty becomes negligible
and the Free oracle risk approaches zero. This gives a connection
between the regional regret problem and minimax estimation of a normal
mean restricted to a bounded interval.

Casella and Strawderman \cite{casella1981boundednormal} established a critical half-width
\(q_*\approx1.05674\), below which a symmetric two-point prior supported
on the endpoints is least favorable. The critical value is determined by

\[
e^{-q_*^2/2}
\mathbb E[\operatorname{sech}(q_*X)]
+
\mathbb E[\operatorname{sech}^2(q_*X)]
=1,
\qquad X\sim N(0,1).
\] The corresponding confidence level in the present construction is

\[
\ell_*=2\Phi(q_*)-1
\approx70.9371\%.
\] Our numerical results suggest a connection between this reference
transition and the direction from which the complete Free risk
approaches the full quadratic risk at strong curvature. However, the
classical transition concerns a least favorable prior for a fixed
parameter space, whereas our procedure constructs its region from the
observation itself.

The classical result therefore provides a reference for interpreting the numerical behavior, rather than a proof of the asymptotic risk direction of the complete adaptive estimator. Improvement observed over a finite SNR window does
not establish improvement throughout the strong-curvature tail.

The confidence level should therefore be selected with regard to the
risk of the complete estimator over the intended operating range, not
coverage alone.

\subsection{5. Numerical Results and Analysis}\label{numerical-experiments}

\subsubsection{5.1 Comparison Rules and Evaluation
Protocol}\label{comparison-rules-and-evaluation-protocol}

The fixed-region comparisons cover four design regions: \([0.3,3.8]\), \([0,3.3]\), \([4,10]\), and \([12,20]\). The Bounded rules for the first two regions are denoted 1A and 1D, respectively. In each region, Bounded and Free are compared against the fixed curvature ridge rule that minimizes uniformly averaged standardized risk over that region (Ridge). For
confidence-interval-based correction, confidence levels of 75\% and 80\%
yield the rules B75, F75, B80, and F80. Their principal adaptive
baseline is one-dimensional HKB-type shrinkage (Sec. 3.3). Linear (L)
and full quadratic (Q) extrapolation are common baselines.

At each evaluation point, the true \(\Gamma\) is held fixed; each
repeated measurement batch provides a new \(T\) and the complete
correction is applied. The primary Gaussian-model metric is standardized
curvature risk. An improvement of at least 5\% over both L and Q is defined by \(r(\Gamma)\leq0.95\min(\Gamma,1)\), and strict improvement by
\(r(\Gamma)<\min(\Gamma,1)\). The fixed-region comparisons report uniformly averaged risk and the fraction of the region satisfying the improvement criterion. For observation-dependent region selection, the corresponding measure is the longest contiguous improvement interval within the weak-curvature evaluation window. Finite-shot Pauli simulations assess performance with estimated
curvature and variance. Calibrated randomized-folding circuit
simulations assess intercept MSE relative to the ideal expectation
value. All methods use shared measurements within each scenario, and
sampling uncertainty is quantified using paired squared-loss
differences.

\textbf{Fixed-proportion baseline.} For any prespecified region
\(I=[A,B]\), let \(m_I=(A+B)/2\). Under the fixed-proportion risk
\(r_c(\Gamma)=c^2+(1-c)^2\Gamma\) derived in Sec. 3.3, the mean risk
with uniform weighting over \(\Gamma\) is \(c^2+m_I(1-c)^2\). Completing
the square yields the unique optimal proportion and its mean risk:

\[
c_I^\star=\frac{A+B}{A+B+2},\qquad
\overline r_{c_I^\star}(I)=\frac{m_I}{1+m_I}.
\] For example, \([0.3,3.8]\) gives \(m_I=2.05\) and
\(c_I^\star\approx0.672131\). This optimal fixed proportion defines the matched-region Ridge baseline, with the regularization interpretation given in Sec. 3.1. A fixed penalty strength need not
produce a fixed proportion when \(v_b\) varies. For joint higher-order
correction, a common fixed proportion remains a meaningful baseline,
whereas multiparameter ridge regression generally shrinks different
directions by different factors.

For a specified evaluation distribution \(\nu\), replace \(m_I\) by
\(m_\nu=\mathbb E_\nu[\Gamma]\). If the same distribution is used for
design and evaluation, the risk reduction of the Free conditional-mean
rule relative to the optimal fixed proportion is the integrated squared
distance between the two actions. The projected Bounded action also
minimizes mean risk within its class, which includes fixed-proportion
rules. In contrast, our regional rules minimize maximum pointwise
regret; uniformly averaged risk is a separate evaluation metric.
Optimization of mean intercept MSE across scenarios with different
additional intercept variances requires weighting by those variances.

\subsubsection{5.2 Gaussian Risk and Improvement
Intervals}\label{gaussian-risk-and-improvement-intervals}

Table 1 reports Gaussian risks obtained by integration with known variance and averaged uniformly over \(\Gamma\) in each design region. The 5\% improvement fraction estimates the proportion of the region satisfying the criterion of Sec. 5.1 from the numerical evaluation.

\Needspace{10\baselineskip}
\textbf{Table 1. Mean standardized risk and 5\% improvement fraction for
fixed design regions.}

\begin{longtable}[]{@{}
  >{\raggedright\arraybackslash}p{(\columnwidth - 4\tabcolsep) * \real{0.3333}}
  >{\raggedright\arraybackslash}p{(\columnwidth - 4\tabcolsep) * \real{0.3333}}
  >{\raggedright\arraybackslash}p{(\columnwidth - 4\tabcolsep) * \real{0.3333}}@{}}
\toprule\noalign{}
\begin{minipage}[b]{\linewidth}\raggedright
Design region
\end{minipage} & \begin{minipage}[b]{\linewidth}\raggedright
Mean risk B / F / Ridge
\end{minipage} & \begin{minipage}[b]{\linewidth}\raggedright
5\% improvement fraction B / F / Ridge
\end{minipage} \\
\midrule\noalign{}
\endhead
\bottomrule\noalign{}
\endlastfoot
\([0,3.3]\) & 0.62355 / 0.60111 / 0.62264 & 85.70\% / 84.38\% /
85.45\% \\
\([0.3,3.8]\) & 0.61590 / 0.58761 / 0.67213 & 93.07\% / 91.01\% /
93.25\% \\
\([4,10]\) & 0.55784 / 0.24168 / 0.87500 & 100\% / 100\% / 100\% \\
\([12,20]\) & 0.54330 / 0.09938 / 0.94118 & 100\% / 100\% / 81.87\% \\
\end{longtable}

In \([0,3.3]\), Bounded has a slightly larger improvement fraction than
Ridge but a slightly higher mean risk. In \([4,10]\), all three rules
achieve the 5\% improvement threshold at all evaluated grid points, and Free
reduces mean risk by 72.38\% relative to Ridge. The region \([12,20]\)
satisfies the H--C criterion of Sec. 4.2. Although \([4,10]\) does not
satisfy that criterion, Free has lower risk than Bounded at every
evaluated grid point. Figure 1 shows the risk curves, including enlarged
views of the weak-curvature intersections between Bounded and Ridge and
the onset of 5\% improvement over L and Q. Outside each region, the
original region-specific weights are retained.

The relative reductions in mean risk also reveal a dependence on the
location of the design region. In \([0,3.3]\), the mean risk of Bounded
is approximately 0.15\% higher than that of Ridge, whereas that of Free
is 3.46\% lower. Over \([0.3,3.8]\), the corresponding risk reductions
are 8.37\% and 12.57\%. The slight disadvantage of Bounded in the
first region is consistent with the distinction in Sec. 5.1 between
minimizing maximum regret and minimizing uniformly averaged risk.
Moreover, in \([0.3,3.8]\), Free achieves the lowest mean risk but has
the smallest 5\% improvement fraction of the three rules. A larger
average reduction therefore need not imply improvement over a larger
portion of the region.

For \([4,10]\) and \([12,20]\), the mean risk reductions of Free
relative to Ridge are 72.38\% and 89.44\%, respectively, compared with
36.25\% and 42.27\% for Bounded. This behavior is consistent with the
oracle analysis of Sec. 3.3: above \(\Gamma=1\), Free can increase the
magnitude of observations for which shrinkage alone is inadequate.
Moreover, at large SNR the sign can be inferred more reliably from the observation, while an independently specified amplitude range constrains the magnitude of the estimate. The H--C criterion provides an
analytical basis for the class selection in \([12,20]\), whereas the
observed dominance in \([4,10]\) remains a numerical result. These
reductions concern standardized curvature risk, not the full intercept
MSE, which also contains the baseline variance identified in Sec. 3.1.

\begin{figure}
\centering
\includegraphics[width=0.95\textwidth,height=\textheight]{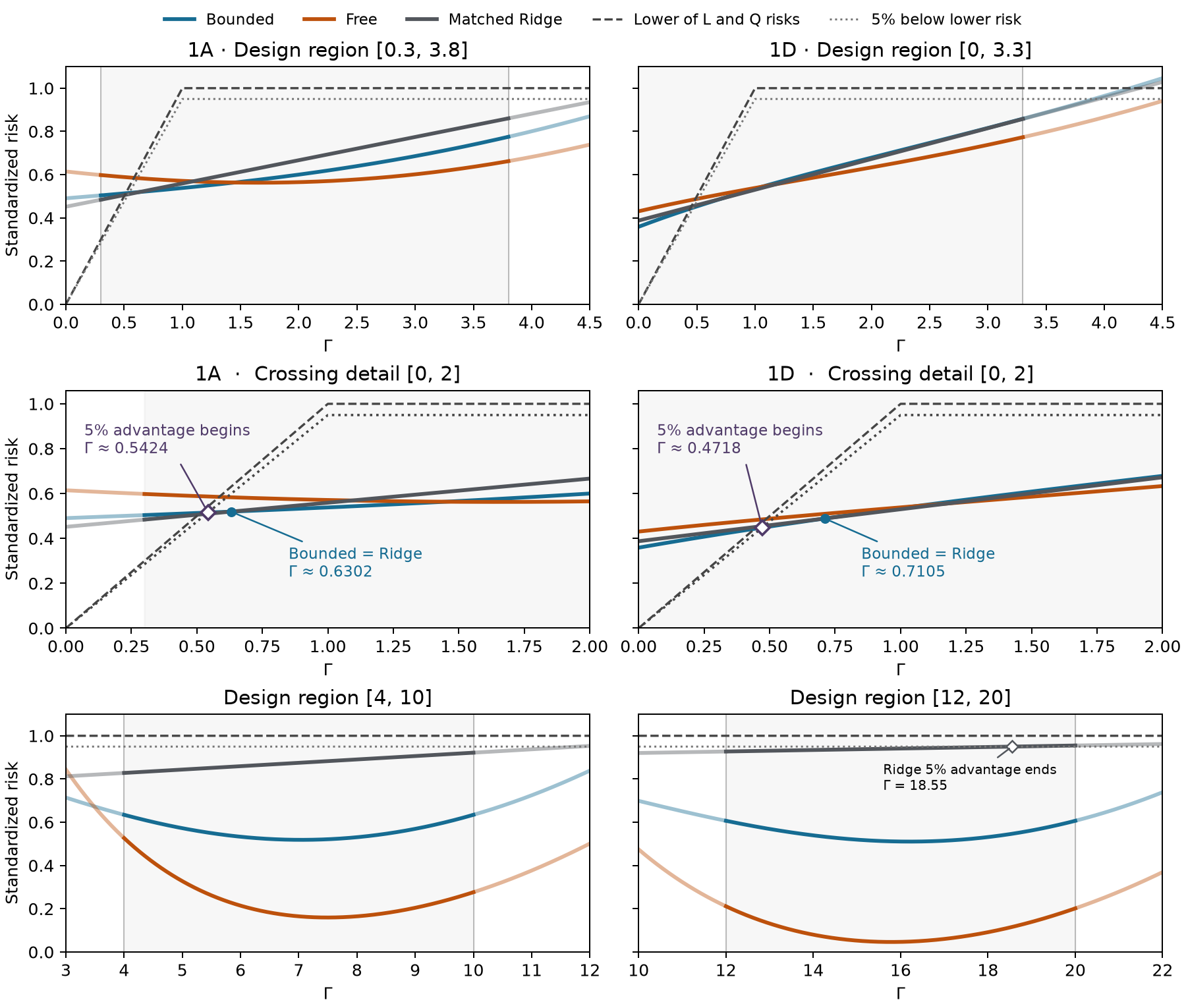}
\caption{Standardized curvature risks for fixed design regions. Enlarged
panels show weak-curvature intersections and improvement thresholds for
the original design regions.}
\end{figure}

For confidence-interval-based correction, Table 2 compares
weak-curvature performance over \(\Gamma\in[0.5,3]\). Risks are averaged
uniformly over this window; improvement lengths refer to the longest
contiguous intervals of simultaneous improvement over L and Q.

\Needspace{11\baselineskip}
\textbf{Table 2. Gaussian risks and improvement lengths for
observation-dependent region selection.}

\begin{longtable}[]{@{}
  >{\raggedright\arraybackslash}p{(\columnwidth - 6\tabcolsep) * \real{0.2000}}
  >{\raggedleft\arraybackslash}p{(\columnwidth - 6\tabcolsep) * \real{0.2667}}
  >{\raggedleft\arraybackslash}p{(\columnwidth - 6\tabcolsep) * \real{0.2667}}
  >{\raggedleft\arraybackslash}p{(\columnwidth - 6\tabcolsep) * \real{0.2667}}@{}}
\toprule\noalign{}
\begin{minipage}[b]{\linewidth}\raggedright
Method
\end{minipage} & \begin{minipage}[b]{\linewidth}\raggedleft
Mean standardized risk
\end{minipage} & \begin{minipage}[b]{\linewidth}\raggedleft
Strict improvement length
\end{minipage} & \begin{minipage}[b]{\linewidth}\raggedleft
5\% improvement length
\end{minipage} \\
\midrule\noalign{}
\endhead
\bottomrule\noalign{}
\endlastfoot
HKB & 0.92081 & 1.396 & 1.032 \\
B75 & 0.87955 & 1.817 & 1.364 \\
B80 & 0.89530 & 1.633 & 1.222 \\
F75 & 1.05397 & 0.284 & 0 \\
F80 & 1.05485 & 0.302 & 0 \\
\end{longtable}

Relative to HKB, B75 reduces mean risk over this window by 4.48\% and
extends the longest 5\% improvement interval by approximately 32\%. At
larger true \(\Gamma\), Free approaches the risk of Q; for example, F75
has risk 1.01732 at \(\Gamma=16\). Figure 2 compares the risk curves and improvement interval lengths. Additional mean-risk comparisons use two-sided 95\% reference intervals constructed at selected observations; these evaluation intervals are distinct from the 75\% and 80\% confidence levels used to design the rules.

Over the weak-curvature window, B80 also reduces the mean risk relative
to HKB, by 2.77\%. In contrast, F75 and F80 have mean risks about 14.46\%
and 14.56\% higher than HKB, respectively, and neither achieves the
5\% simultaneous improvement threshold within this window. Thus, the
benefit of relaxing the weight constraint in a prespecified region does
not generally carry over to observation-dependent region selection.

A possible explanation combines the sampling properties in Sec. 2.3 with the oracle mechanism in Sec. 3.3. In the weak-curvature regime, an
unusually large observation can produce a design region containing
larger SNR candidates and can also be amplified by the Free rule
designed for that region. Since the same observation is used for both
operations, independent range information is not available to constrain
such fluctuations. Bounded prevents amplification beyond the observed
curvature magnitude. This mechanism is consistent with the risk
ordering in Table 2, although the present experiments do not isolate
its contribution to the excess risk. The distinction is also why the
complete risk in Sec. 4.4, rather than a fixed-region guarantee, is
required for comparing these estimators.

\begin{figure}
\centering
\includegraphics[width=0.95\textwidth,height=\textheight]{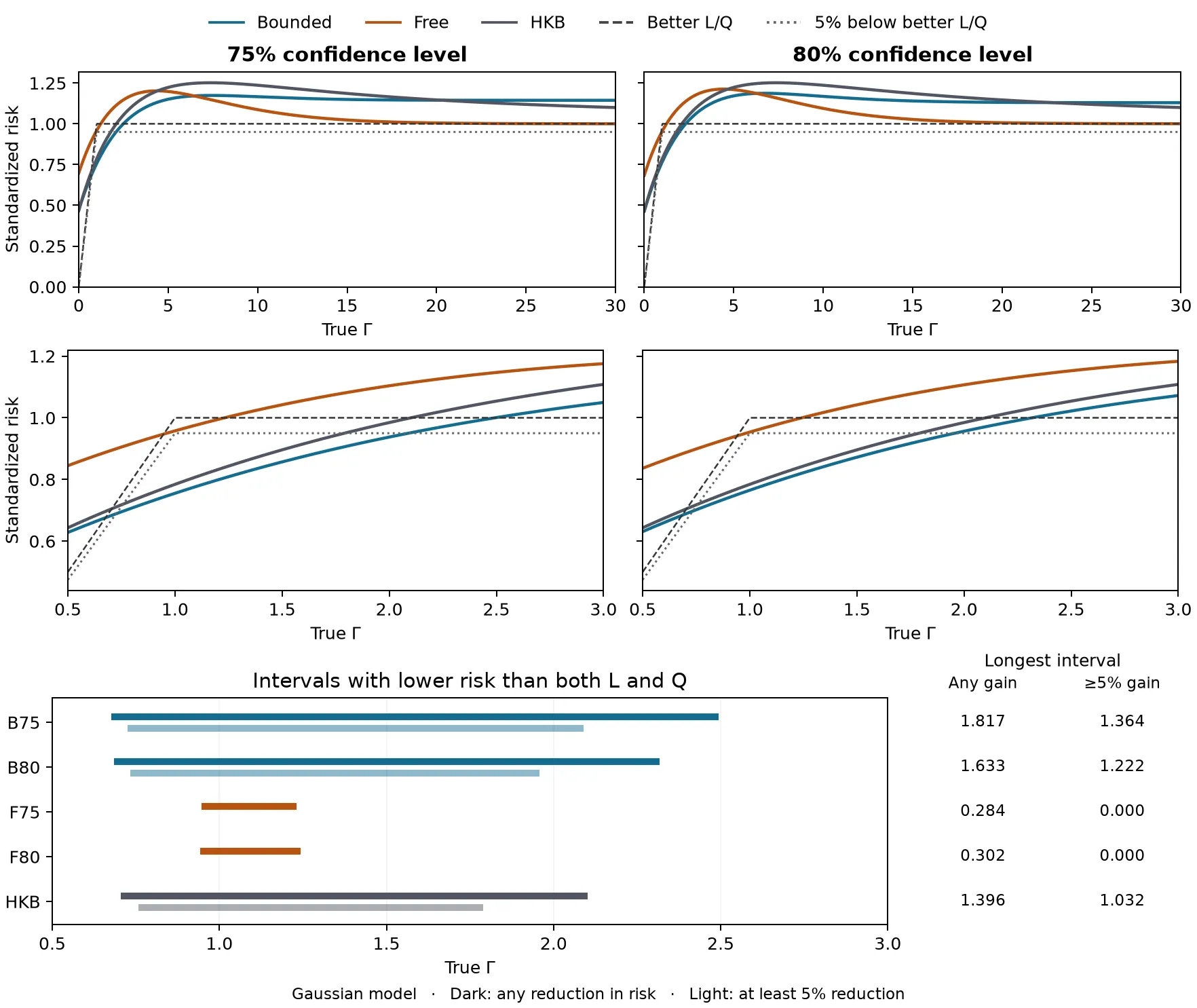}
\caption{Gaussian standardized risks and lengths of improvement
intervals for confidence-interval-based correction. The weak-curvature
panel and interval-length comparison use the evaluation window specified
in the text.}
\end{figure}

Monte Carlo simulations provide a numerical check of the risk integrals.
For Free designed over \([12,20]\) at \(\Gamma=16\), the integrated and
simulated risks are 0.04681 and 0.04680. For B75 at \(\Gamma=1\), they
are 0.75532 and 0.75320. Of the 68 pointwise 95\% Monte Carlo intervals
for paired risk differences, 64 contain the corresponding theoretical
values.

As a further fixed-region example, take the 80\% interval
\([4.764,22.521]\) corresponding to \(t=12\) as a prespecified design
region. Although the H--C criterion is not satisfied, the smallest
relative risk reduction of Free versus Bounded on the evaluation grid is
approximately 9.28\%.

\textbf{Numerical checks of confidence-level effects.} At \(\Gamma=0\),
the complete estimator is an odd function with zero mean, so its risk
equals the variance of the standardized curvature estimator. The
magnitude constraint of Bounded immediately gives
\(r_{B,\ell}(0)\leq\mathbb E[Z^2]=1\). Gaussian integration gives 0.4670
for HKB, 0.4708 for B75, 0.4642 for B80, 0.6974 for F75, and 0.6840 for
F80. Thus, the relative variances at zero curvature depend on the
specific correction rule.

In particular, the Free rules have substantially greater risk at zero
than HKB and the Bounded rules. Since there is no true curvature to
recover at this point, this difference represents a statistical cost
of introducing a nonzero correction. Together with Table 2, the
comparison suggests that permitting amplification is less advantageous
when the available data provide weak evidence of curvature.

Table 3 summarizes the numerical integration results for the complete
Free estimator over \(\Gamma\in[0,40]\). Improvement endpoints are
approximate and are obtained by interpolation at sign changes of the
risk difference. An interval extending ``to 40'' reaches the right
boundary of the evaluation window; no behavior beyond that boundary is
inferred.

\Needspace{20\baselineskip}
\textbf{Table 3. Numerically detected strict improvement intervals of
Free at different confidence levels.}

\begin{longtable}[]{@{}
  >{\raggedright\arraybackslash}p{(\columnwidth - 6\tabcolsep) * \real{0.2308}}
  >{\raggedright\arraybackslash}p{(\columnwidth - 6\tabcolsep) * \real{0.2308}}
  >{\raggedright\arraybackslash}p{(\columnwidth - 6\tabcolsep) * \real{0.2308}}
  >{\raggedleft\arraybackslash}p{(\columnwidth - 6\tabcolsep) * \real{0.3077}}@{}}
\toprule\noalign{}
\begin{minipage}[b]{\linewidth}\raggedright
Confidence level
\end{minipage} & \begin{minipage}[b]{\linewidth}\raggedright
Improvement interval near \(\Gamma=1\)
\end{minipage} & \begin{minipage}[b]{\linewidth}\raggedright
Additional improvement interval in the same window
\end{minipage} & \begin{minipage}[b]{\linewidth}\raggedleft
\(r_\ell(4)\)
\end{minipage} \\
\midrule\noalign{}
\endhead
\bottomrule\noalign{}
\endlastfoot
40\% & Not detected & Approximately 29.68 to 40 & 1.193 \\
60\% & \((0.974,1.117)\) & Approximately 28.69 to 40 & 1.189 \\
68.27\% & \((0.960,1.181)\) & Approximately 29.58 to 40 & 1.192 \\
Reference critical level \(\ell_*\) & \((0.955,1.203)\) & Approximately
30.58 to 40 & 1.195 \\
71\% & \((0.955,1.204)\) & Approximately 30.69 to 40 & 1.195 \\
75\% & \((0.947,1.231)\) & Not detected & 1.201 \\
95\% & \((0.967,1.121)\) & Not detected & 1.227 \\
98\% & \((0.988,1.048)\) & Not detected & 1.194 \\
99\% & Not detected & Not detected & 1.166 \\
\end{longtable}

The 71\% confidence level illustrates the distinction between local
improvement and improvement at large SNR. Although it exceeds the
classical reference level \(\ell_*\), an improvement interval is
observed from \(\Gamma\approx30.69\) to 40. The finite window does not
establish whether this interval extends indefinitely. At 75\% and 95\%,
only an interval near the baseline intersection is detected within the
window. This interval narrows at 98\% and is not detected at 99\%.
Conversely, at 40\%, improvement occurs at large SNR within the window,
but the risk at \(\Gamma=1\) is approximately 1.004. Thus, the classical
reference transition and the condition \(r_\ell(1)<1\) concern distinct
properties.

For two improvement intervals to be connected, strict improvement must
hold at every intermediate SNR. Among 21 tested confidence levels from
5\% to 99.5\%, the minimum computed risk at \(\Gamma=4\) is 1.141.
Retaining every other interpolation node in the observation variable
changes these risks by less than 0.003 at this point. The results
support a gap between the two types of improvement for the levels
examined. The evaluation grid has spacing 0.02 in \(\Gamma\). A trial at
99.9\% was excluded because it failed the regional optimization-error
screening criterion. These numerical checks do not exclude untested
confidence levels or establish a universal higher-confidence threshold
beyond which the entire improvement set is empty.

\subsubsection{5.3 Finite Counts and Randomized-Folding
Circuits}\label{finite-counts-and-randomized-folding-circuits}

The Pauli-count simulations use the exactly quadratic response
\(F(\lambda)=0.4-0.3\lambda+b\lambda^2\). In the controlled grid, each
scenario uses 8,000 shots at each of \(\lambda=1,2,3\). Node means and
variances are estimated from the same counts, with a floor of
\(10^{-12}\) on each estimated node-mean variance before fitting and
computing \(\widehat v_b\). The floor is inactive throughout this grid.
At three distinct nodes, the quadratic fit is an interpolation, so the
curvature-estimation coefficients are fixed by the nodes. Over
\([0.3,3.8]\), the region-averaged standardized risks of Bounded and
Free are 8.35\% and 12.55\% lower than that of matched Ridge,
respectively. For same-batch region selection over \([0.5,3]\), the
longest 5\% improvement intervals of B75 and HKB have lengths 1.429 and
1.045. When the L/Q baseline risks are estimated from the same batches,
the corresponding lengths are 1.367 and 1.040. A further set of 29
scenarios was evaluated using its original shot allocations; these
settings are retained in the internal experiment records.

For the three-node design, the Pauli risk reductions relative to Ridge
are close to the Gaussian values of 8.37\% and 12.57\%. The differences
are less than 0.03 percentage points in each case. Likewise, B75
retains a longer 5\% improvement interval than HKB when the baseline
risks are estimated from finite counts rather than taken from the
Gaussian reference. These comparisons support the use of the Gaussian
risk formulation in this particular finite-shot setting. The fixed
curvature-estimation coefficients and the inactive variance floor help
separate the effect of estimating the variance scale from changes in
the quadratic coefficient estimator. The results do not establish the
same accuracy for arbitrary shot budgets or node configurations.

In the circuit simulations, a single qubit is prepared in
\(\lvert+\rangle\), followed by \(R_z(\pi/3)\) and \(R_z(-\pi/6)\) and a
final measurement of \(X\). For \(\lambda\in[1,3]\), each logical gate
is independently folded once with probability \(r=(\lambda-1)/2\). The
four folding patterns occur with probabilities \((1-r)^2\), \(r(1-r)\),
\(r(1-r)\), and \(r^2\), respectively. Their average response is
therefore at most quadratic in \(\lambda\). Amplitude damping follows
each physical gate, with transverse attenuation factors \(1-\epsilon\)
and \((1-3\epsilon)/(1-\epsilon)^2\) for the forward and inverse gates,
respectively, where \(0\leq\epsilon\leq1/3\). Under this calibrated
noise model, the average response is

\[
F(\lambda)=E_{\rm id}(1-\epsilon\lambda)^2,\qquad
E_{\rm id}=\cos(\pi/6),\qquad b=E_{\rm id}\epsilon^2.
\] Extrapolating to \(\lambda=0\) is equivalent to evaluating the signed
combination of the four pattern responses at \(r=-1/2\), with the form
of two combined first-order Taylor mitigation layers \cite{bar2026kik}. The
chosen calibration ensures that the intercept agrees with the ideal
expectation value. We use five nodes \(1,1.5,2,2.5,3\), 4,800 shots per
node per batch, and 50,000 repeated batches per scenario. Variances are
estimated from the same counts; the scenarios are calibrated using the
true curvature and node variances. The representative in-region SNRs are
\(0.2,1,3.25\) for 1D, \(0.75,1,3.25\) for 1A, \(4,7,10\) for
\([4,10]\), and \(12,16,20\) for \([12,20]\). Some scenarios are reused
for confidence-interval-based and out-of-region comparisons.

Table 4 reports representative physical intercept MSEs and pointwise
95\% Monte Carlo intervals for the paired absolute MSE differences
(baseline minus proposed method).

\Needspace{12\baselineskip}
\textbf{Table 4. Representative intercept MSEs in calibrated
randomized-folding circuit simulations.}

\begin{longtable}[]{@{}
  >{\raggedright\arraybackslash}p{(\columnwidth - 10\tabcolsep) * \real{0.18}}
  >{\raggedleft\arraybackslash}p{(\columnwidth - 10\tabcolsep) * \real{0.11}}
  >{\raggedright\arraybackslash}p{(\columnwidth - 10\tabcolsep) * \real{0.12}}
  >{\raggedleft\arraybackslash}p{(\columnwidth - 10\tabcolsep) * \real{0.17}}
  >{\raggedleft\arraybackslash}p{(\columnwidth - 10\tabcolsep) * \real{0.17}}
  >{\raggedright\arraybackslash}p{(\columnwidth - 10\tabcolsep) * \real{0.25}}@{}}
\toprule\noalign{}
\begin{minipage}[b]{\linewidth}\raggedright
Rule
\end{minipage} & \begin{minipage}[b]{\linewidth}\raggedleft
True \(\Gamma\)
\end{minipage} & \begin{minipage}[b]{\linewidth}\raggedright
Baseline
\end{minipage} & \begin{minipage}[b]{\linewidth}\raggedleft
Method MSE
\end{minipage} & \begin{minipage}[b]{\linewidth}\raggedleft
Baseline MSE
\end{minipage} & \begin{minipage}[b]{\linewidth}\raggedright
Paired difference interval
\end{minipage} \\
\midrule\noalign{}
\endhead
\bottomrule\noalign{}
\endlastfoot
B75 & 1 & HKB & 0.001684 & 0.001739 & \([5.24,5.76]\times10^{-5}\) \\
F75 & 16 & Q & 0.002837 & 0.002795 & \([-4.61,-3.86]\times10^{-5}\) \\
Free over \([0.3,3.8]\) & 4 & Q & 0.001796 & 0.002491 &
\([6.69,7.21]\times10^{-4}\) \\
Free over \([0.3,3.8]\) & 0.2 & L & 0.001155 & 0.000515 &
\([-6.54,-6.27]\times10^{-4}\) \\
\end{longtable}

At \(\Gamma=1\), B75 has 3.16\% lower MSE than HKB and 21.51\% and
21.60\% lower MSE than L and Q, respectively. At \(\Gamma=16\), F75 has
12.55\% lower MSE than HKB but 1.51\% higher MSE than Q. The Free rule
designed for \([0.3,3.8]\) continues to outperform Q at \(\Gamma=4\),
with a simulated reduction of 27.89\%, close to the Gaussian prediction
of 28.24\%. At \(\Gamma=0.2\), below its design region, its MSE is
approximately 2.25 times that of L. These out-of-region results
illustrate both the possible benefit and the risk of using a fixed
design region outside its intended range.

The circuit results further show that risk improvement is not limited
to the standardized curvature estimate. Near the reference boundary
\(\Gamma=1\), B75 reduces the intercept MSE relative to both L and Q,
consistent with partial correction balancing the two sources of error
identified in Secs. 3.1 and 3.2. At \(\Gamma=16\), F75 substantially
improves on HKB but retains a small excess MSE relative to Q; the
negative paired difference interval in Table 4 supports this ordering.
The contrast between the two out-of-region examples also emphasizes
that the fixed-region risk bounds are conditional on the true SNR
belonging to the intended region. Improvement beyond the upper endpoint
in one example cannot be taken as evidence of general robustness to
region misspecification.

\subsubsection{5.4 Intercept SNR for Sequentially Added Correction
Terms}\label{intercept-snr-for-sequentially-added-correction-terms}

Following the sequential analysis in Sec. 3.4, we construct responses
whose true highest degrees are \(k=1,2,3\) and fit two adjacent
polynomial orders to each response:

\[
E_k(\lambda)=E_0+b\sum_{j=1}^{k}\lambda^j,\qquad
\Delta_k=\widehat E_k(0)-\widehat E_{k-1}(0),\qquad E_0=-0.12.
\] Both intercepts entering \(\Delta_k\) are computed from the same
batch of observations. The signal is the signed mean displacement
\(\mathbb E[\Delta_k]\), and the noise is the standard deviation across
batches, \(\operatorname{SD}(\Delta_k)\). In this subsection, the SNR is the amplitude ratio (the absolute signal divided by the noise standard deviation), rather than the squared SNR used elsewhere. With fixed, known covariance and a nonzero
intercept projection of the newly introduced term, the projection
coefficient cancels in this ratio, and the SNR equals
\(\sqrt{\Gamma_k}\).

The Gaussian comparison uses nine nodes \(\lambda=1,1.25,\ldots,3\)
with a total measurement budget of 24,000 shots. To isolate the effect of increasing polynomial order from changes in measurement variance, the covariance is fixed using the cubic reference response \(F_{\mathrm{ref}}(\lambda)=E_0+
0.0016(\lambda+\lambda^2+\lambda^3)\), with diagonal entries
\((1-F_{\mathrm{ref}}(\lambda_i)^2)/n_i\), where \(n_i\) is the
reference shot count at node \(i\). The same covariance is used for all
polynomial degrees and coefficient values. The comparisons share 50,000
Gaussian perturbations, generated with the base random seed 2026120113.
Table 5 reports results for the common coefficient \(b=0.035\).

\Needspace{10\baselineskip}
\textbf{Table 5. Intercept displacement, sampling noise, and SNR for
successive increases in polynomial degree.}

\begin{longtable}[]{@{}
  >{\raggedleft\arraybackslash}p{(\columnwidth - 8\tabcolsep) * \real{0.2000}}
  >{\raggedleft\arraybackslash}p{(\columnwidth - 8\tabcolsep) * \real{0.2000}}
  >{\raggedleft\arraybackslash}p{(\columnwidth - 8\tabcolsep) * \real{0.2000}}
  >{\raggedleft\arraybackslash}p{(\columnwidth - 8\tabcolsep) * \real{0.2000}}
  >{\raggedleft\arraybackslash}p{(\columnwidth - 8\tabcolsep) * \real{0.2000}}@{}}
\toprule\noalign{}
\begin{minipage}[b]{\linewidth}\raggedleft
Increase in order
\end{minipage} & \begin{minipage}[b]{\linewidth}\raggedleft
Theoretical intercept displacement
\end{minipage} & \begin{minipage}[b]{\linewidth}\raggedleft
Paired noise standard deviation
\end{minipage} & \begin{minipage}[b]{\linewidth}\raggedleft
Theoretical SNR
\end{minipage} & \begin{minipage}[b]{\linewidth}\raggedleft
Simulated SNR
\end{minipage} \\
\midrule\noalign{}
\endhead
\bottomrule\noalign{}
\endlastfoot
Constant to linear & \(-0.06993\) & 0.01989 & 3.5152 & 3.4981 \\
Linear to quadratic & \(+0.12531\) & 0.06293 & 1.9913 & 1.9811 \\
Quadratic to cubic & \(-0.22820\) & 0.21306 & 1.0711 & 1.0726 \\
\end{longtable}

Under this measurement design, the magnitude of the intercept
displacement increases with the order, but sampling noise increases
faster. The coefficient magnitudes required for the three increments to
attain an SNR of one are approximately \(0.0100\), \(0.0176\), and
\(0.0327\). Finite-shot Pauli checks use the same nodes and shot
allocation, with readouts generated from the true response of each order
and variances estimated from the corresponding batch. At \(b=0.025\),
the three SNRs are \(2.50\), \(1.42\), and \(0.87\). Figure 3 illustrates the dependence of the Gaussian amplitude SNR on the coefficient magnitude. The comparison concerns adjacent polynomial
degrees under the specified design. Omitting an arbitrary individual
term from the full cubic model instead requires recomputing its
projection and variance for the retained design columns.

From the constant-to-linear to the quadratic-to-cubic comparison in
Table 5, the magnitude of the theoretical intercept displacement
increases by a factor of approximately 3.26, whereas its standard
deviation increases by a factor of approximately 10.71. Thus, the
larger contribution of a newly introduced term to the intercept does
not necessarily make it easier to estimate reliably. The finite-shot
Pauli SNRs at \(b=0.025\) correspond to squared values of approximately
6.25, 2.02, and 0.76, respectively. Under the known-covariance reference
model with an unbiased higher-order intercept, Secs. 3.2 and 3.4 imply
that a squared SNR of one separates the regimes in which the higher-
and lower-order intercept estimates have smaller MSE. The last Pauli
value is below this threshold, illustrating why even a nonzero cubic
term may not justify full cubic extrapolation under a finite measurement
budget. This comparison concerns the statistical resolvability of the
increment; it does not directly demonstrate a cubic adaptive-correction
MSE improvement under estimated covariance.

\begin{figure}
\centering
\includegraphics[width=0.95\textwidth,height=\textheight]{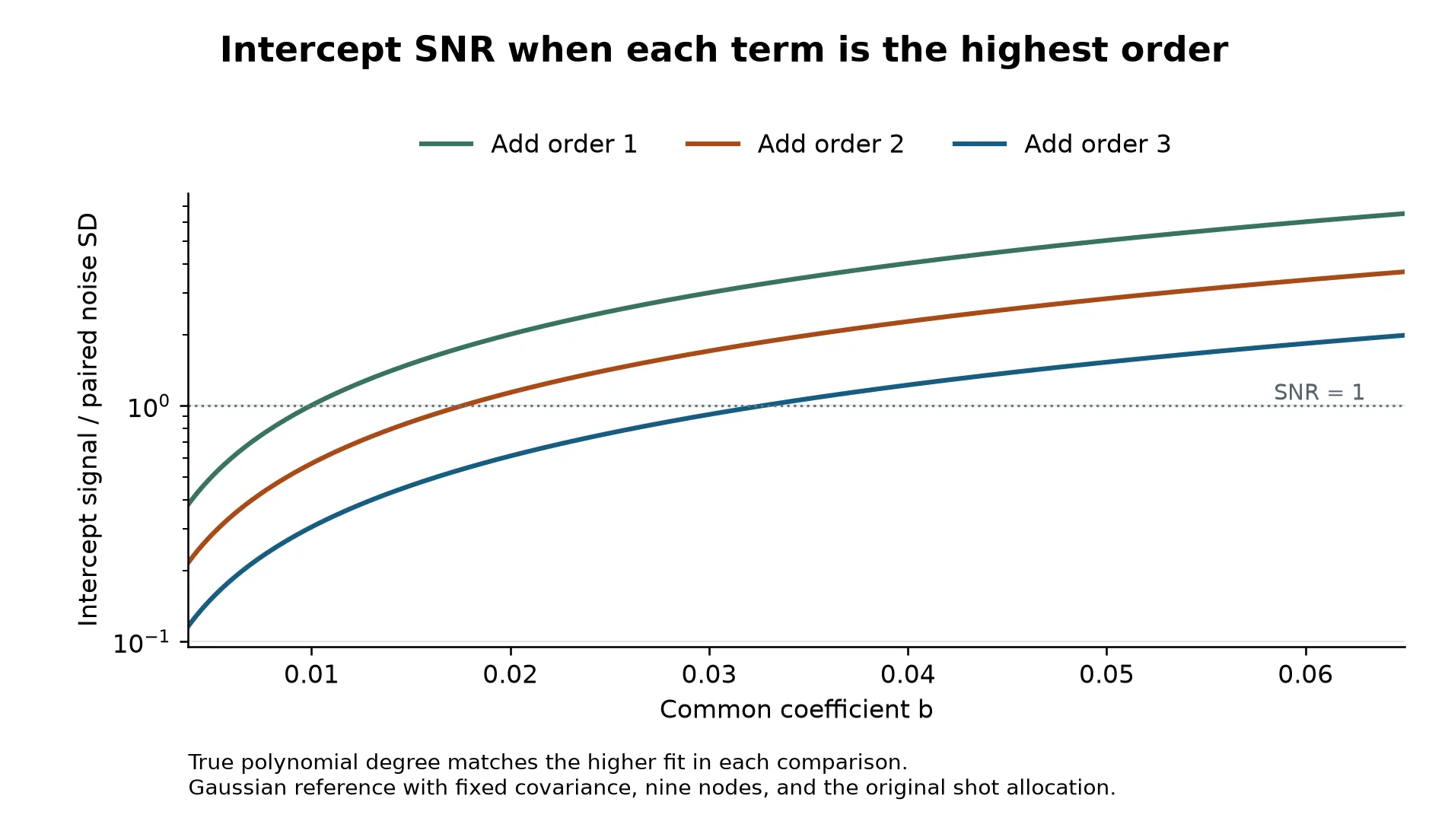}
\caption{SNR of the intercept increment for successive increases in
polynomial degree, with the higher degree taken as the true highest
degree in each comparison.}
\end{figure}

\subsection{6. Robustness to Variance Estimation Errors and Weight
Misspecification}\label{robustness-to-variance-estimation-errors-and-weight-misspecification}

The comparisons in Sec. 5 assume known measurement covariance or
covariance estimated from finite counts. Covariance estimation affects
both the relative fitting weights and the variance scale supplied to the
correction rule. Even when the fitted coefficients change little, an
error in the denominator can alter \(T\) and hence the correction
magnitude. We examine these effects using independent Pauli counts,
Gaussian data with controlled weight perturbations, and circuit
simulations with repeated measurements of the same folding pattern.

\subsubsection{6.1 Variance and Weight Errors in Independent Pauli
Measurements}\label{variance-and-weight-errors-in-independent-pauli-measurements}

Following the independent readout model of Sec. 2.2, let
\(s_i=(1-F_i^2)/n_i\) be the true variance of the node mean,
\(\widehat s_i\) its estimate before applying a floor, and
\(d_i=(\widehat s_i-s_i)/s_i\) the relative error. The Pauli
fourth-moment calculation in Appendix B gives \(\mathbb E[d_i]=0\) and

\[
\operatorname{Var}(d_i)=\frac{4F_i^2}{n_i(1-F_i^2)}
+\frac{2}{n_i(n_i-1)}.
\] When \(F_i\) is fixed and bounded away from \(\pm1\), the relative
standard deviation typically decreases as \(n_i^{-1/2}\). At \(F_i=0\),
the first term vanishes and the rate becomes \(n_i^{-1}\). When the
variance floor is inactive and \(\widehat s_i>0\), the relative error in
the inverse-variance weight is \(-d_i/(1+d_i)\). Thus, small variance
estimation errors produce changes in the weights of the same order. When
\(F_i\) approaches \(\pm1\), the rare outcome may be absent from an
entire batch, in which case the variance floor determines the weight of
that node.

For fixed curvature-estimator coefficients, Appendix B gives an upper
bound on the relative standard deviation of \(\widehat v_b\) and bounds
the effects of denominator estimation on the mean and standard deviation
of \(T\). In the three-node comparison of Sec. 5.3, both calculations
use the same \(\widehat b\), differing only in whether the true or
estimated variance is used as the denominator. Across 173 scenarios with
\(\Gamma\in[0,3]\), the maximum relative standard deviation of
\(\widehat v_b\) is 0.3613\%, and the largest absolute difference
between the sample means of the two statistics is 0.00403.

\subsubsection{6.2 Propagation of Weight Errors to the
Intercept}\label{propagation-of-weight-errors-to-the-intercept}

Suppose the actual fit uses a fixed positive-definite weight matrix
\(P\) and the true observation covariance is \(\Sigma\). Let
\(\lambda_-\) and \(\lambda_+\) be the smallest and largest eigenvalues
of \(\Sigma^{1/2}P\Sigma^{1/2}\), respectively, and define
\(c=(\lambda_++\lambda_-)/2\) and
\(\varepsilon_W=(\lambda_+-\lambda_-)/(\lambda_++\lambda_-)\). The
factor \(c\) represents the overall scale, while \(\varepsilon_W\)
measures the deviation of the weights from the ideal weights after
removing that scale. For independent nodes, these eigenvalues are simply
the ratios of the weights used at the nodes to their true weights.

For a full-column-rank design matrix \(X_d\), let
\(A_P=(X_d^{\mathsf T}P X_d)^{-1}X_d^{\mathsf T}P\) denote the linear
mapping from observations to fitted coefficients, and let
\(C_W=A_W\Sigma A_W^{\mathsf T}\) be the coefficient covariance under
ideal weighting. Write \(\Delta_A=A_P-A_W\). Because \(\Delta_A X_d=0\),
the ideal GLS error and the coefficient increment induced by weight
misspecification are uncorrelated. Consequently,

\[
A_P\Sigma A_P^{\mathsf T}-C_W
=\Delta_A\Sigma\Delta_A^{\mathsf T}
\preceq \left(\frac{\varepsilon_W}{1-\varepsilon_W}\right)^2 C_W .
\] Here, \(\preceq\) indicates that the bound applies to the variance of
any linear combination of the coefficients. To obtain the upper bound,
write \(\Sigma^{-1/2}X_d=QR\), where the columns of \(Q\) are
orthonormal and \(R\) is invertible. Define
\(D=\Sigma^{1/2}P\Sigma^{1/2}/c-I\), whose spectral norm is
\(\varepsilon_W\). Substitution into \(A_P\) gives
\(\Delta_A\Sigma^{1/2}=R^{-1}(I+Q^{\mathsf T}DQ)^{-1}Q^{\mathsf T}D(I-QQ^{\mathsf T})\).
The norm of the product on the right excluding \(R^{-1}\) is at most
\(\varepsilon_W/(1-\varepsilon_W)\). Since \(C_W=R^{-1}R^{-\mathsf T}\),
the stated bound follows. For example, at \(\varepsilon_W=0.10\), the
upper bound on the increase in coefficient variance is approximately
1.24\%.

When the linear and quadratic fits share \(P\), the intercept identity
of Sec. 3.1 still holds for each batch, but the intercept error and
curvature estimate may be correlated under the true covariance. Let
\(\ell\) and \(\mathbf a=(a_1,\ldots,a_m)^{\mathsf T}\) be the
corresponding estimation weights for the linear intercept and quadratic
coefficient, and let
\(v_b^{\rm true}=\mathbf a^{\mathsf T}\Sigma\mathbf a\) be the actual
curvature variance. Since \(\ell^{\mathsf T}P^{-1}\mathbf a=0\), the
cross-covariance of the two fitting errors is
\(\rho=\ell^{\mathsf T}(\Sigma-cP^{-1})\mathbf a\). Applying the
relative deviation bound between \(\Sigma\) and \(cP^{-1}\) gives
\(|\rho|\leq [\varepsilon_W/(1-\varepsilon_W)]\sqrt{V_L v_b^{\rm true}}\).
Thus, the cross-covariance may arise at first order in the weight
perturbation, and the additional intercept variance of full quadratic
fitting relative to linear fitting is
\(\kappa^2v_b^{\rm true}+2\kappa\rho\).

Under the correctly specified quadratic response and the fixed-weight
Gaussian model, let \(e_g=g(\widehat b)-b\) be the error in the
corrected curvature estimate, where \(g\) uses a fixed variance scale,
and let \(V_L\) denote the actual variance of the linear intercept.
Expanding the squared intercept error and using the Gaussian conditional
mean yields

\[
\operatorname{MSE}(\widehat E_\gamma;E_0)
=V_L+\kappa^2\mathbb E[e_g^2]
+2\kappa\frac{\rho}{v_b^{\rm true}}\,\mathbb E[(\widehat b-b)e_g].
\] The cross term captures the interaction between linear intercept
fluctuations and curvature correction. Its sign depends on the error
correlation and the correction rule. The covariance bounds apply to
fixed weights and conditionally to weights obtained from independent
pilot data. With same-batch estimated weights, the fitting map and
measurement errors are correlated. For a correctly specified quadratic
model, both fitting maps recover the same quadratic coefficient from the
true response. With fixed nodes, node variances per shot bounded away from zero, proportional growth in shot counts, and an asymptotically inactive variance floor (for example, no floor or one that decreases sufficiently rapidly), the change in the curvature
estimate is therefore a product of the relative weight error and the
observation error, of order \(O_p(n^{-1})\), where \(n\) denotes the
common sampling scale.

Even when \(P=cW\), so that the fits coincide in every batch, the
nominal curvature variance obtained by substituting \(P\) into Eq. (4)
is \(1/c\) times the true variance, rescaling \(T\) to
\(cT_{\mathrm{ref}}\). This shifts the location at which the weight of a
fixed-region rule is evaluated and changes the design region of a
confidence-interval-based rule. For the Free rule over \([A,B]\) in Sec.
4.1, if \(v_b^{\mathrm{use}}\) is used as the correction variance, the
magnitude of the corrected curvature is at most
\(\sqrt{Bv_b^{\mathrm{use}}}\). If \(v_b^{\mathrm{use}}\) is
underestimated to such an extent that this upper bound lies below the
true curvature magnitude, a curvature error remains in every measurement
batch. Under small calibration perturbations, the intercept MSE of a
fixed-region rule varies continuously with the perturbation.
Preservation of the risk ordering also depends on the original risk
difference.

\subsubsection{6.3 Variance Underestimation Due to Grouped
Sampling}\label{variance-underestimation-due-to-grouped-sampling}

Suppose that at node \(i\), \(J_i\) circuit settings are drawn
independently from the same distribution, with \(k\) repeated
measurements per setting and \(n_i=kJ_i\) total shots. Let \(f_U\)
denote the conditional Pauli expectation for random setting \(U\) and
let \(F_i=\mathbb E_U[f_U]\). If the readouts are independent
conditional on the setting, the law of total variance gives

\[
\operatorname{Var}(Y_i)=\frac{1-F_i^2}{n_i}
     +\frac{k-1}{n_i}\operatorname{Var}_U(f_U).
\] The second term arises because readouts within the same setting share
a conditional expectation. Whenever the expectations differ across
settings and \(k>1\), applying the independent-sampling variance formula
systematically underestimates uncertainty. Similarly, when the response
drifts over time, variability across time periods must be estimated
according to the actual execution structure. Experiments have directly
detected and tracked drift in quantum processors \cite{proctor2020drift}.

Holding the total shot count fixed for the circuit in Sec. 5.3 and
repeating each folding pattern 100 times, the true \(v_b\) under fixed
fitting weights is \(4.6804\times10^{-4}\), whereas \(\widehat v_b\)
calculated under the assumption of independent readouts averages
\(2.1543\times10^{-4}\), an underestimation of approximately 54.0\%. In
another paired circuit simulation at \(\Gamma=1\), the curvature fit is
held fixed within each batch, and only the variance estimate supplied to
the correction rule is changed. Replacing the variance estimate grouped
by pattern with the independent-readout estimate increases the sample
mean of \(T\) from 1.985 to 3.601 and the intercept MSE of B75 from
0.002854 to 0.003011, an increase of approximately 5.49\%.

\subsubsection{6.4 Paired Simulation
Validation}\label{paired-simulation-validation}

The paired simulations use the exactly quadratic response and five measurement nodes of the circuit in Sec. 5.3, with 4,800 shots per node and 100,000 repeated batches per scenario in the standard setting. The same batch of data is fitted
using the true covariance, covariance estimated from the current batch,
or a prespecified misspecified covariance. The independent Pauli group
includes \(\Gamma=0,1,7,16\) and a near-deterministic scenario in which
the expectation at one node is 0.9999. The Gaussian group additionally
examines overall weight scaling, relative errors in individual node
weights, and neglect of inter-node correlations. The fixed-region rules
retain the designs of Sec. 5, using \([12,20]\) at \(\Gamma=16\);
confidence-interval-based correction uses B75 and F75.

With the physical response held fixed, increasing the number of shots
per node from 1,200 to 4,800 and then to 19,200 reduces the 95th
percentile of \(\varepsilon_W\) from 7.77\% to 3.86\% and 1.94\%,
respectively. The root mean square of the paired differences in
\(\widehat b\) induced by replacing the weights decreases from
\(8.12\times10^{-4}\) to \(2.02\times10^{-4}\) and
\(5.06\times10^{-5}\). In the Gaussian comparison at \(\Gamma=16\),
increasing the relative weight perturbation from 5\% to 10\% increases
the actual curvature variance by 0.063\% and 0.255\%, respectively, and
the absolute cross-covariance increases from \(7.13\times10^{-6}\) to
\(1.41\times10^{-5}\). These observations are consistent with the
different perturbation orders of coefficient variance and
cross-covariance.

Table 6 reports relative changes in intercept MSE against the same rule
using correct weights and variance. Positive values indicate increased
MSE. The standard Pauli row gives the range over four curvature SNRs;
the remaining Gaussian perturbations use \(\Gamma=16\).

\Needspace{19\baselineskip}
\textbf{Table 6. Sensitivity of intercept MSE to covariance and weight
misspecification.}

\begin{longtable}[]{@{}
  >{\raggedright\arraybackslash}p{(\columnwidth - 8\tabcolsep) * \real{0.36}}
  >{\raggedleft\arraybackslash}p{(\columnwidth - 8\tabcolsep) * \real{0.16}}
  >{\raggedleft\arraybackslash}p{(\columnwidth - 8\tabcolsep) * \real{0.16}}
  >{\raggedleft\arraybackslash}p{(\columnwidth - 8\tabcolsep) * \real{0.16}}
  >{\raggedleft\arraybackslash}p{(\columnwidth - 8\tabcolsep) * \real{0.16}}@{}}
\toprule\noalign{}
\begin{minipage}[b]{\linewidth}\raggedright
Setting
\end{minipage} & \begin{minipage}[b]{\linewidth}\raggedleft
Fixed-region Bounded
\end{minipage} & \begin{minipage}[b]{\linewidth}\raggedleft
Fixed-region Free
\end{minipage} & \begin{minipage}[b]{\linewidth}\raggedleft
B75
\end{minipage} & \begin{minipage}[b]{\linewidth}\raggedleft
F75
\end{minipage} \\
\midrule\noalign{}
\endhead
\bottomrule\noalign{}
\endlastfoot
Standard Pauli, same-batch estimation & \ensuremath{-}0.02\% to +0.58\% & \ensuremath{-}2.62\% to
+0.58\% & +0.10\% to +0.41\% & \ensuremath{-}0.08\% to +0.17\% \\
Near-deterministic Pauli, same-batch estimation, \(\Gamma=1\) & +1.65\%
& +1.94\% & \ensuremath{-}0.08\% & \ensuremath{-}0.34\% \\
Gaussian, alternating ±10\% perturbations of node weights & +0.82\% &
+9.61\% & \ensuremath{-}0.69\% & \ensuremath{-}0.02\% \\
Gaussian, all weights multiplied by 1.25 & +10.70\% & +72.81\% & \ensuremath{-}2.42\%
& \ensuremath{-}0.66\% \\
Gaussian, all weights multiplied by 2 & +115.84\% & +561.71\% & \ensuremath{-}5.94\%
& \ensuremath{-}1.23\% \\
Gaussian, inter-node correlations ignored & +16.90\% & +107.33\% &
+4.16\% & +1.61\% \\
As above, using actual curvature variance in the denominator & \ensuremath{-}0.05\% &
\ensuremath{-}0.56\% & +0.07\% & +0.01\% \\
\end{longtable}

In the standard independent Pauli settings, same-batch estimation
changes the MSE of each of the four rules by less than 3\%. When an
equal number of independent pilot counts is used instead to estimate the
weights and variance, the MSE changes for all four rules are
approximately within 0.10\%. In the near-deterministic scenario, the
variance floor is activated in 78.72\% of batches, yet the MSE changes
for all four rules in the table remain below 2\%.

In the Gaussian example that neglects inter-node correlations, replacing
only the denominator of \(T\) reduces the MSE deviation of fixed-region
Free from \(+107.33\%\) to \(-0.56\%\), indicating that the variance
scale is the main source of error in this example. At \(\Gamma=16\),
multiplying all weights by 2 causes fixed-region Free to have MSE 7.03\%
higher than matched Ridge. Scale errors in the opposite direction can
also reverse the ordering. In the Gaussian risk comparison over
\([12,20]\), setting only the curvature variance used at the correction
stage to twice its true value changes the region-averaged standardized
risk of Free relative to matched Ridge from 89.44\% lower to 84.55\%
higher.

\subsection{7. Discussion}\label{discussion}

The effectiveness of fixed-region correction depends on the reliability
of independent range information. The near-zero bound of Sec. 4.2 shows
that narrowing a region containing zero extends improvement to weaker
curvature, although the optimal fixed Ridge rule has the same
leading-order improvement boundary. At strong curvature, a wider region
covers more possible values but provides a weaker constraint on
curvature magnitude. For example, evaluated over \([12,20]\), Free rules
designed for \([12,20]\) and \([12,40]\) have mean risks of 0.09938 and
0.50353, respectively. Evaluated instead over \([20,40]\), their mean
risks are 1.69942 and 0.51493. The choice of region must therefore
account for the risk of excluding the true SNR as well as the risk
within the region.

The confidence-interval-based approach selects its design region
according to coverage. However, its risk depends jointly on the region
and the observation used for correction. In the weak-curvature regime,
fluctuations and right skewness of the squared statistic can introduce
relatively large SNR candidates into the selected region, limiting the
benefits of correction at weak curvature. Selecting regions to optimize
the risk of the complete estimator subject to a coverage requirement
remains an open problem.

A rule that switches between Bounded and Free on the basis of the current statistic is not equivalent to either estimator used without switching.
For example, at true \(\Gamma=24\) in the circuit simulation, switching
from B75 to F75 when \(T\ge24\) gives an MSE of 0.003862, compared with
0.003265 for B75 and 0.002896 for F75. This example illustrates why
unconditional risk rankings cannot establish the effectiveness of a
switch triggered by the same measurement data: losses must also be
assessed on the triggering event.

Beyond the choice of correction region, the extension to higher-order correction requires care when the polynomial intercept is not the ideal expectation value. In the circuit
of Sec. 5.3, the noise calibration ensures equality by construction. For
more complex circuits, approximation error at the zero-noise point must
also be considered. As the decomposition in Appendix C shows, a nonzero
higher-order intercept bias can change the MSE ranking implied by
standardized risk. In addition, the experiment of Sec. 5.4 measures the
resolvability of successive higher-order intercept increments rather
than directly establishing the risk improvement of adaptive correction
at every polynomial degree.

\subsection{8. Conclusion}\label{conclusion}

This work develops a risk-adaptive approach to higher-order correction in finite-shot ZNE. By applying a common weight to the total intercept increment from newly introduced terms, the method minimizes maximum regret over a design region. For the principal example of linear-to-quadratic correction, the analysis establishes risk bounds and sufficient conditions for selecting Free over Bounded when reliable independent range information is available. In the absence of such information, confidence interval inversion constructs a region from the current measurements, and the risk is evaluated for the complete observation-dependent procedure. In the weak-curvature experiments,
confidence-interval-based Bounded correction extends the interval of
simultaneous improvement over linear and quadratic extrapolation
relative to HKB shrinkage. The results clarify how the measurement
variance, available SNR range information, and adequacy of the response
model affect the achievable improvement in finite-shot extrapolation.

\subsection{Appendix A. Proof of the Risk Bound for Near-Zero Design
Regions}\label{appendix-a.-proof-of-the-risk-bound-for-near-zero-design-regions}

This appendix proves the risk bound for near-zero design regions in Sec.
4.2.

Fix \(0<W\le1\) and abbreviate \(g=\Gamma\) and \(\delta=\delta_W\). For
an odd rule, the risks at \(\mu=\pm\sqrt g\) are identical, so the risk
can be evaluated under the equally weighted mixture
\(P_g=\tfrac12 N(\sqrt g,1)+\tfrac12 N(-\sqrt g,1)\). When the magnitude
\(\sqrt g\) is known, the conditional mean of the signed curvature is
\(\eta_g(z)=\sqrt g\tanh(\sqrt g\,z)\). By the squared-loss
decomposition, the regret of a rule at \(g\) equals
\(E_{P_g}[(\delta-\eta_g)^2]\). For \(z>0\), the actions associated with
the different magnitudes satisfy
\(0\le\eta_g(z)\le\eta_W(z)\le Wz\le z\) and belong to both Bounded and
Free. Projecting the positive-half-axis output of any rule onto
\([0,\eta_W(z)]\) and extending it oddly to the negative half-axis can
simultaneously reduce its squared distances to all \(\eta_g\). Because
\(dP_g/dP_0\ge e^{-W/2}\), if the projection changes the rule on a set
of positive measure, the maximum regret strictly decreases. Thus, the
two classes have the same optimal value over this region, and their
exact optimal rules satisfy the stated output bounds almost everywhere.

The feasible rule \(\eta_W/2\) has regret at each \(g\) of at most
\(E_{P_g}[\eta_W^2]/4\). Since the distribution of \(|Z|\) is
stochastically increasing in \(g\) and \(\eta_W^2\) increases with
\(|Z|\), this upper bound is maximized at \(W\), where it is only one
quarter of the regret of the identically zero rule. The optimal rule is
therefore nonzero. For \(z>0\), the monotonicity of \(\tanh(x)/x\)
implies \(\eta_g(z)\ge(g/W)\eta_W(z)\). If \(g>W/2\), substitution into
\(r_W(g)-g=E_{P_g}[\delta^2-2\delta\eta_g]\) gives a strictly negative
value.

Now suppose \(W\le0.1\). Let \(\|\cdot\|_0\) denote the root mean square
under \(P_0=N(0,1)\). Since \(|\eta_W(Z)|\le W|Z|\) and
\(E_{P_g}[Z^2]=1+g\), the candidate rule \(\eta_W/2\) gives the upper
bound \(H_0^2=W^2(1+W)/4\) on the optimal maximum regret, with
\(H_0>0\). Applying this bound at both endpoints \(g=0,W\) and using
\(|\tanh x-x|\le|x|^3/3\), \(E_0[Z^6]=15\), and the density-ratio lower
bound above gives

\[
\|\delta\|_0\le H_0,\qquad
\|\delta-WZ\|_0\le H_1=e^{W/4}H_0+\frac{\sqrt{15}}{3}W^2.
\] Since \(\|WZ\|_0=W\), both norms are also at least \(W-H_1\). Using
\(\sqrt{1+W}\le1+W/2\) and \(e^{W/4}\le1+0.26W\) yields
\(H_1\le W(1/2+1.7W)\). Therefore, both \(u=\|\delta\|_0^2\) and
\(v_0=\|\delta-WZ\|_0^2\) differ from \(W^2/4\) in absolute value by
less than \(2W^3\). Expanding the second square gives

\[
u-2gE_0[Z\delta]=(1-g/W)u+(g/W)v_0-gW .
\] To control the error in changing the measure from \(P_0\) to \(P_g\),
let \(q_g=e^{-g/2}\cosh(\sqrt g Z)\) and
\(h_g=e^{-g/2}\sqrt g\sinh(\sqrt g Z)\). The exact risk difference is
\(E_0[q_g\delta^2-2h_g\delta]\). The normal moment-generating function
gives \(\|q_g-1\|_0=\sqrt{\cosh(g)-1}\le0.72g\) and
\(\|h_g-gZ\|_0=\sqrt{g(\sinh(g)-g)}\le0.42g^2\), both valid for
\(0\le g\le0.1\). By the Cauchy--Schwarz inequality and
\(|\delta(Z)|\le W|Z|\), the error from the change of measure is at most
\(0.72\sqrt3\,W^2g+0.84H_0g^2\le1.7W^3\). Combining this with \(2W^3\)
from the preceding expression proves Eq. (10). Comparing the risk
difference with zero and using the result for \(g>W/2\) gives Eq. (11).

\subsection{Appendix B. Finite-Sample Bounds and Numerical Checks for
Denominator Estimation under Independent Pauli
Measurements}\label{appendix-b.-finite-sample-bounds-and-numerical-checks-for-denominator-estimation-under-independent-pauli-measurements}

\textbf{Finite-sample bounds.} To quantify the variance estimation error
discussed in Sec. 2.3, adopt the independent measurement and
fixed-weight conditions of Eq. (8), and assume \(v_b>0\) and
\(\mathbb E[\widehat b]=b\). Define \(\sigma_i^2=1-F_i^2\),
\(\Delta_v=(\widehat v_b-v_b)/v_b\),
\(u_b=\operatorname{SD}(\widehat v_b)/v_b\), and
\(\|X\|_p=(\mathbb E|X|^p)^{1/p}\). The fourth central moment of a
single Pauli readout is \(\sigma_i^4+4F_i^2\sigma_i^2\). Substituting
this into the variance formula for the sample variance and using
independence across nodes yields

\[
u_b^2=\frac{1}{v_b^2}\sum_i\frac{a_i^4}{n_i^2}
\left(\frac{4F_i^2\sigma_i^2}{n_i}+\frac{2\sigma_i^4}{n_i(n_i-1)}\right).
\] For nodes with \(\sigma_i^2>0\), let
\(\omega_i=a_i^2\sigma_i^2/(n_i v_b)\) denote the fraction of the true
variance contributed by node \(i\); the remaining nodes contribute zero.
The expression above is the sum of the variances of the relative
variance estimation errors at the nodes, weighted by \(\omega_i^2\).
Define \(n_{\min}=\min_{i:a_i\ne0}n_i\) and
\(\eta=\min_{i:a_i\ne0}\sigma_i^2\). If \(\eta>0\), then
\(\sum_i\omega_i^2\leq1\) implies

\[
u_b\leq\sqrt{\frac{4(1-\eta)}{n_{\min}\eta}+\frac{2}{n_{\min}(n_{\min}-1)}}.
\] This bound summarizes the relative error in terms of the minimum
number of shots and the minimum single-shot variance. For the same
\(\widehat b\), when \(\widehat v_b>0\) and the variance floor is
inactive, \(T-T_{\mathrm{ref}}=-T_{\mathrm{ref}}\Delta_v/(1+\Delta_v)\).
Controlling fluctuations in \(T\) therefore requires bounding the
relative variance estimation error and accounting for the probability of
an underestimated denominator.

To control errors when the denominator approaches zero, let \(f_i>0\) be
the predetermined floor for the variance estimate of the mean at node
\(i\). Let \(\widetilde v_b\) be the variance estimate obtained by
applying floors nodewise and weighting by \(a_i^2\), and compute
\(T=\widehat b^2/\widetilde v_b\). Let \(r_f=\sum_i a_i^2 f_i/v_b\) be
the ratio of the aggregate floor to the true variance. Then
\(\widetilde v_b/v_b\geq r_f\) and
\(0\leq (\widetilde v_b-\widehat v_b)/v_b\leq r_f\).

Define \(S_b=\sum_i a_i^4/(n_i^3 v_b^2)\). Changing one readout at node
\(i\) changes \(Y_i\) by at most \(2/n_i\) in absolute value, and the
absolute sum of the two means before and after the change is at most
\(2(n_i-1)/n_i\). Consequently, \(\Delta_v\) changes by at most
\(4a_i^2/(n_i^2 v_b)\). Reveal the independent readouts sequentially and
apply Hoeffding's lemma \cite{hoeffding1963inequalities} to the conditional-expectation
increments of \(\Delta_v\). The sum of the squared lengths of the ranges
of these increments is at most \(16S_b\), giving
\(\Pr(\Delta_v\leq-x)\leq e^{-x^2/(8S_b)}\), with the same bound for the
upper tail. Integrating both tail probabilities gives
\(\|\Delta_v\|_4\leq4\sqrt{S_b}\).

Let \(W=(\widehat b-b)/\sqrt{v_b}\) and \(q_b=\sum_i a_i^2/(n_i v_b)\).
Applying Hoeffding's inequality to the independent weighted readouts
forming \(W\) gives \(\Pr(|W|>x)\leq2e^{-x^2/(2q_b)}\). Integration
yields \(\|W\|_8\leq768^{1/8}\sqrt{q_b}\). Since
\(T_{\mathrm{ref}}=(b/\sqrt{v_b}+W)^2\), it follows that
\(\|T_{\mathrm{ref}}\|_4\leq M_b=(\sqrt{\Gamma}+768^{1/8}\sqrt{q_b})^2\).
This fourth-moment norm bound controls the product of perturbations in
the numerator and denominator estimated from the same batch.

For any \(0<\epsilon<1\), on the event \(\Delta_v\geq-\epsilon\), we
have
\(|T-T_{\mathrm{ref}}|\leq T_{\mathrm{ref}}(|\Delta_v|+r_f)/(1-\epsilon)\).
On its complement, the variance floor gives
\(|T-T_{\mathrm{ref}}|\leq c_fT_{\mathrm{ref}}\), where
\(c_f=\max(1,r_f^{-1})\). Applying the Cauchy--Schwarz and Hölder
inequalities separately on these two events gives

\[
\begin{aligned}
\bigl|\mathbb E[T]-\mathbb E[T_{\mathrm{ref}}]\bigr|
&\leq M_b\left(\frac{u_b+r_f}{1-\epsilon}+c_f e^{-\epsilon^2/(16S_b)}\right),\\
\bigl|\operatorname{SD}(T)-\operatorname{SD}(T_{\mathrm{ref}})\bigr|
&\leq M_b\left(\frac{4\sqrt{S_b}+r_f}{1-\epsilon}+c_f e^{-\epsilon^2/(32S_b)}\right).
\end{aligned}
\] The difference in standard deviations is bounded by
\(\|T-T_{\mathrm{ref}}\|_2\). The exponential terms in the bounds arise
from events where the denominator is too small, while the remaining
terms quantify the variance estimation error and effect of the floor on
typical samples. If \(\eta>0\), then \(q_b\leq 1/\eta\) and
\(S_b\leq1/(n_{\min}\eta^2)\), making the dependence of these bounds on
shot counts and node readout distributions explicit.

\textbf{Same-batch numerical check for Sec. 5.3.} We use 173 scenarios
on the controlled grid with \(\Gamma\in[0,3]\), each with 100,000
repeated batches and 8,000 shots at each of three nodes per batch. The
curvature weights for three-point quadratic interpolation are
\((1/2,-1,1/2)\). For each batch, we retain the same \(\widehat b\) and
compute \(T_{\mathrm{ref}}\) and \(T\) using the true and estimated
variances, respectively. Substituting the node responses into the exact
variance formula in this appendix gives a maximum
\(\operatorname{SD}(\widehat v_b)/v_b\) of approximately 0.3613\% across
these scenarios. In the archived results, the maximum absolute relative
deviation of the sample mean of \(\widehat v_b\) from \(v_b\) is
approximately 0.00262\%, and the largest absolute difference between the
sample means of the two statistics is approximately 0.00403. The
variance floor is not activated in any scenario. This paired comparison
quantifies the effect of replacing only the denominator in these
scenarios.

\subsection{Appendix C. Model Bias and Strong Duality on Finite
Candidate
Sets}\label{appendix-c.-model-bias-and-strong-duality-on-finite-candidate-sets}

\textbf{General decomposition of intercept MSE.} By the intercept
identity of Sec. 3.1,
\(\mathbb E[\widehat E_L]-E_0=B_Q-\kappa b_{\mathrm{eff}}\). For the
Gaussian reference rule with known variance, the estimation error is
therefore \(\eta_L+B_Q+\kappa\sqrt{v_b}[\delta(Z)-\mu_{\mathrm{eff}}]\).
Since \(\eta_L\) has zero mean and is independent of \(Z\), expanding
the squared error yields

\[
\begin{aligned}
\operatorname{MSE}(\widehat E_\gamma;E_0)
={}&V_L+(V_Q-V_L)r_\delta(\Gamma_{\mathrm{eff}})+B_Q^2\\
&+2B_Q\kappa\sqrt{v_b}\,
\mathbb E_{\mu_{\mathrm{eff}}}[\delta(Z)-\mu_{\mathrm{eff}}].
\end{aligned}
\] The last term varies with the bias of the correction action. Even
when two methods have a definite ordering in standardized risk, the
interaction term involving intercept model bias may reverse their
ordering in intercept MSE. The common-weight case in Sec. 3.4 follows
analogously, using the total intercept increment \(\widehat S\), its
standardized observation \(Z_S\), and the intercept bias of the
higher-order fit.

\textbf{Strong duality on finite candidate sets.} Let
\(\bar f=K^{-1}\sum_{i=1}^K f_{g_i}\). All actions with finite risk can
be placed in the Hilbert space \(L^2(\bar f)\). Since
\(f_{g_i}/\bar f\le K\), each \(R_i\) is a convex functional continuous
in the \(L^2(\bar f)\) norm. The odd symmetry, sign-preserving
constraint, and magnitude constraint for Bounded define closed convex
sets for the original rule classes. For all candidate points,
\(\lvert\eta_{g_i}(z)\rvert\le\sqrt B\), with the same sign as \(z\).
Projecting the action onto the sign-preserving range with magnitude at
most \(\sqrt B\) can reduce or preserve the conditional squared loss at
every point while retaining the original Bounded constraint. We can
therefore optimize over this bounded closed convex set without changing
the original optimal value.

This set is compact in the weak topology of \(L^2(\bar f)\). Convexity
and norm continuity of each \(R_i\) imply weak lower semicontinuity, and
the objective is continuous and affine on the dual simplex. Sion's
minimax theorem therefore applies \cite{sion1958minimax}. On the action side, the
maximum regret attains its minimum by weak compactness and lower
semicontinuity. On the dual side, the minimum weighted regret is the
infimum of a family of continuous affine functions, hence upper
semicontinuous, and attains its maximum on the compact simplex
\(\Delta_K\). For fixed optimal dual weights, the observation density is
everywhere positive and the conditionally optimal action under weighted
squared loss is unique almost everywhere. It is thus the minimax regret
action on the finite candidate set. Every candidate point with positive
optimal dual weight attains the maximum regret under the optimal action;
otherwise, the weighted regret would be strictly below the maximum,
contradicting strong duality.

For a continuous design region with finite endpoints, the same bound on
action magnitude can be imposed. For all \(\Gamma\in[A,B]\),
\(f_\Gamma/f_B\le e^{B/2}\). Taking \(f_B\) as the weight in the
square-integrable function space, each pointwise regret is weakly lower
semicontinuous, and its supremum is also weakly lower semicontinuous.
Hence, the primal problem over the continuous region attains its
optimum. This existence result is distinct from whether the numerical
procedure identifies all extrema of the continuous risk.

\subsection{Appendix D. Analytical Bounds for Regional Class
Selection}\label{appendix-d.-analytical-bounds-for-regional-class-selection}

\textbf{Upper bound on Free regret.} Let \(\mu=\sqrt\Gamma\). The Free
oracle for known magnitude is \(\eta_\mu(z)=\mu\tanh(\mu z)\). Setting
\(y=|\mu z|\) gives

\[
\left|\partial_\mu\eta_\mu(z)\right|
=f(y):=\tanh y+y\operatorname{sech}^2y,
\qquad
f'(y)=2\operatorname{sech}^2y\,[1-y\tanh y],
\] where \(\operatorname{sech}y=1/\cosh y\). The function \(y\tanh y\)
is strictly increasing on the positive half-axis, so \(f\) attains its
maximum at \(\kappa_*\), with \(f(\kappa_*)=\kappa_*\). Take the
midpoint of the magnitude interval \(m=(\sqrt A+\sqrt B)/2\) and use
\(\eta_m\) as a feasible Free rule. The squared-distance identity in
Sec. 3.3 and the mean value theorem give

\[
\begin{aligned}
r_{\eta_m}(\Gamma)-o_F(\Gamma)
&=\mathbb E_\Gamma[(\eta_m(Z)-\eta_\mu(Z))^2]\\
&\le\kappa_*^2(m-\mu)^2
\le\frac{\kappa_*^2}{4}(\sqrt B-\sqrt A)^2.
\end{aligned}
\] Taking the supremum over the region and noting that the optimal value
cannot exceed the objective value of any feasible rule establishes the
result.

The inequality \(\kappa_*<6/5\) follows from \((6/5)\tanh(6/5)>1\) and
monotonicity. The former inequality is equivalent to \(\exp(12/5)>11\),
which follows from a finite partial sum of the exponential series. Thus,
\(6/5\) gives a slightly conservative strict upper bound.

\textbf{Lower bound on the oracle risk difference.} Let
\(\mu=\sqrt\Gamma\). For a positive observation \(x\), the Free
magnitude oracle is \(\eta_\mu(x)=\mu\tanh(\mu x)\), and the Bounded
magnitude oracle is \(\min\{x,\eta_\mu(x)\}\). Here the oracle knows
only the magnitude and still obeys the odd-rule constraint. Completing
the square in the squared losses associated with pairs of positive and
negative observations gives the exact risk difference

\[
d(\Gamma)=\int_0^\infty(\eta_\mu(x)-x)_+^2
\{\phi(x-\mu)+\phi(x+\mu)\}\,dx.
\] Retain only the integration contribution from \(x=\mu-u\),
\(0\le u\le v\); all remaining contributions are nonnegative. Since
\(\mu\ge\sqrt A\), this segment satisfies \(x\ge\sqrt A-v=1\). Using
\(1-\tanh y\le2e^{-2y}\) gives

\[
\begin{aligned}
\eta_\mu(x)-x
&=u-\mu[1-\tanh(\mu x)]\\
&\ge u-2\mu e^{-2\mu x}
\ge u-2\sqrt B e^{-2\sqrt A}=u-e.
\end{aligned}
\] Moreover, \(\phi(x-\mu)+\phi(x+\mu)=\phi(u)+\phi(2\mu-u)\ge\phi(u)\).
Hence,

\[
d(\Gamma)\ge\int_0^v(u-e)_+^2\phi(u)\,du=H_I,
\qquad\Gamma\in[A,B].
\] The integral can be evaluated by expanding \((u-e)^2\) and using
standard normal integral identities. When \(A\le1\), this criterion sets
\(H_I=0\). For \(\Gamma\le1\), \(\eta_\mu(x)\le\mu^2x=\Gamma x\le x\),
so the two oracles coincide at that point and the oracle risk difference
cannot have a strictly positive uniform lower bound over the entire
region. This does not preclude a risk difference between two specific
rules over parts of the region.

The criterion requires only the endpoints \(A,B\) and the standard
normal distribution function. Varying the lower limit of the observation
integral between \(0\) and \(\sqrt A\) yields alternative lower bounds.

When \(v>e\), the closed-form expression for the integral is

\[
H_I=(1+e^2)[\Phi(v)-\Phi(e)]
+(2e-v)\phi(v)-e\phi(e).
\] \textbf{Alternative endpoint criterion.} Let \(a=\sqrt A\geq1\),
\(w=\sqrt B-a\), and \(m=a+w/2\). For a true amplitude
\(\mu\in[a,a+w]\), consider the feasible Free action
\(d(z)=m\operatorname{sgn}(z)\), with \(d(0)=0\). Its risk is

\[
r_d(\mu^2)=(m-\mu)^2+4m\mu\Phi(-\mu).
\] By the normal tail bound \(\mu\Phi(-\mu)\leq\phi(\mu)\) and
monotonicity of \(\phi\) on the positive half-axis,

\[
r_d(\mu^2)\leq\frac{w^2}{4}+(4a+2w)\phi(a).
\] Because the Free oracle risk is nonnegative, the right-hand side also
bounds \(V_F(I)\). The feasible sign rule with known amplitude,
\(\mu\operatorname{sgn}(z)\), gives
\(o_F(\mu^2)\leq4\mu^2\Phi(-\mu)\leq4a\phi(a)\); the last inequality
uses the fact that \(x\phi(x)\) is nonincreasing for \(x\geq1\). Thus,
for an exact region-optimal Free rule,

\[
r_F(\mu^2)\leq\frac{w^2}{4}+(8a+2w)\phi(a).
\] For any Bounded rule and true mean \(\mu>0\), on the event
\(0\leq Z\leq\mu\), its action satisfies \(0\leq\delta(Z)\leq Z\), so
its squared error is at least \((\mu-Z)^2\). Consequently,

\[
r_B(\mu^2)\geq\int_0^\mu u^2\phi(u)\,du
\geq\frac12-a\phi(a)-\Phi(-a).
\] Subtracting the Free upper bound from the Bounded lower bound yields
the claimed uniform lower bound \(J(A,B)\). An additional verified Free
optimization error \(\varepsilon\) reduces this lower bound by at most
\(\varepsilon\).

\bibliographystyle{unsrtnat}
\bibliography{references}

\end{document}